\pdfoutput=1
\documentclass[10pt]{article}
\usepackage[preprint]{tmlr}

\usepackage{amsmath,amsfonts,bm}

\def\eqref#1{equation~\ref{#1}}

\def\1{\bm{1}}

\DeclareMathAlphabet{\mathsfit}{\encodingdefault}{\sfdefault}{m}{sl}
\SetMathAlphabet{\mathsfit}{bold}{\encodingdefault}{\sfdefault}{bx}{n}

\usepackage{amsthm}
\usepackage{hyperref}
\usepackage{natbib}
\usepackage{url}
\usepackage{array}
\usepackage{stmaryrd}
\usepackage{tabularx}
\usepackage{xcolor}
\usepackage{amsmath}
\usepackage{amsfonts}
\usepackage{graphicx}
\usepackage{booktabs}
\usepackage{algorithm}
\usepackage{algpseudocode}
\usepackage{subcaption}
\usepackage{mathtools}
\usepackage{enumitem}
\usepackage{stmaryrd}
\usepackage{tcolorbox}
\usepackage{tikz}
\usetikzlibrary{shapes}
\usepackage{threeparttable}
\usepackage{textcomp}
\tcbuselibrary{skins,breakable}
\usepackage{makecell, booktabs}
\usepackage{wrapfig}
\usepackage{tikz}
\usepackage{graphicx}
\usepackage{amssymb}
\usepackage{mathabx}

\newtheorem{problem}{Problem}
\tcbset{
  problembox/.style={
    enhanced, breakable,
    colback=blue!3!white, colframe=blue!40!black,
    boxrule=0.6pt, arc=1.5mm,
    left=2mm, right=2mm, top=1.5mm, bottom=1.5mm,
    attach boxed title to top left={yshift=-2mm, xshift=3mm},
    boxed title style={colback=blue!40!black, arc=1mm,
      left=1.5mm, right=1.5mm, top=0.5mm, bottom=0.5mm},
    fonttitle=\bfseries\small\sffamily\color{white}
  }
}

\usepackage{cleveref}
\usepackage{moresize,booktabs}
\usepackage[utf8]{inputenc}
\usepackage{lipsum}
\usepackage{scalerel}
\hypersetup{
    colorlinks=true,
    linkcolor=blue,
    urlcolor=blue,
    pdftitle={},
    pdfpagemode=FullScreen,
    }
\makeatletter
\newcommand{\removelatexerror}{\let\@latex@error\@gobble}
\makeatother
\allowdisplaybreaks

\usetikzlibrary{shapes.geometric, arrows}
\usetikzlibrary{calc, fit, arrows}
\newtheorem{theorem}{Theorem}[section]
\newtheorem{assumption}[theorem]{Assumption}

\newtheorem{definition}[theorem]{Definition}
\newtheorem{lemma}[theorem]{Lemma}
\newtheorem{remark}[theorem]{Remark}

\title{Guaranteed Transfer of Tabular Q-Learning Policies to Continuous Spaces under Incremental Stability$^1$}

\author{\name P Sangeerth \email sangeerthp@iisc.ac.in \\
      \addr Center for Cyber-Physical Systems,\\ Indian Institute of Science,\\ Bengaluru, India
      \AND
      \name Pushpak Jagtap \email pushpak@iisc.ac.in \\
      \addr Center for Cyber-Physical Systems,\\ Indian Institute of Science,\\ Bengaluru, India
      }

\def\month{12}
\def\year{2026}
\def\openreview{\url{https://openreview.net/forum?id=3pFDg7V1TH}}

\begin{document}

\maketitle
\footnotetext[1]{$^*$ This work was supported in part by the ANRF Advanced Research Grant, and the Siemens fellowship.}
\begin{abstract}
{Tabular Q-learning offers convergence guarantees for optimal policy synthesis, but applying it to continuous-space systems requires learning on a discretized model. Due to quantization errors, a policy synthesized on the discrete-space model may not satisfy the specification on the continuous-space system. This paper presents a framework that transfers policies synthesized on a discrete-space model to a continuous-space system for a class of incrementally stabilizable systems, with formal guarantees of specification satisfaction. A low-level feedback controller renders the continuous-space system incrementally input-to-state stable ($\delta$-ISS) with respect to an external input, and a high-level tabular Q-learning agent, trained on the discrete-space model of this incrementally stabilized system, generates a sequence of external inputs that is applied open-loop to the continuous closed-loop system. We derive a sufficient condition on the grid resolution under which the continuous trajectory remains within a bound $\epsilon$ of the discrete trajectory. Using this bound, we show that the continuous-space system satisfies the original reach-avoid-stay or stability specification, and that its discounted return differs from the value predicted by the discrete model by $\mathcal{O}(\epsilon)$. The framework is illustrated in simulation on an omnidirectional robot, a two-degree-of-freedom helicopter, and an inverted pendulum. Videos are available at \href{https://youtu.be/hBAsAopkTe8}{this link$^2$}\footnotetext[2]{\url{https://youtu.be/hBAsAopkTe8}}.}
\end{abstract}

\section{Introduction}

{Reinforcement learning (RL) has emerged as an effective paradigm for synthesizing optimal behaviors without requiring an explicit model of the environment \citep{sutton1998reinforcement}, with notable success in domains with discrete state spaces \citep{mnih2015human, mnih2013playing}. Many control and robotics problems, however, involve systems that evolve in continuous state and action spaces \citep{gu2016continuous, seyde2022solving}. For such systems, Q-learning can be combined with function approximation, as in Deep Q-Networks (DQN), but DQN lacks convergence guarantees, and \citet{gopalan2025does} show that it can converge to suboptimal policies and perform worse than tabular Q-learning. Tabular Q-learning, in contrast, converges to an optimal policy under appropriate conditions, but only on a finite state space. Applying it to a continuous-space system therefore requires discretizing the state space into a finite collection of cells \citep{powell2007approximate, badica2022experiments}, and the choice of grid resolution involves a trade-off between computational cost and the accuracy of the resulting discrete model.}

{Existing discretization methods range from multiresolution grids \citep{lampton2009multiresolution, lampton2010multi} to adaptive Voronoi partitioning \citep{sinclair2020adaptive, sinclair2022adaptive, hoerger2022adaptive}. However, these methods share a common limitation \citep{jiang1999convergence}: since the discrete-space model computes successor states from cell centers, a continuous trajectory starting from an arbitrary point within a cell may deviate from the trajectory predicted by the discrete-space model. These deviations can accumulate over time, so a policy that satisfies a specification on the discrete-space model may violate it on the continuous-space system. Since both share the same underlying dynamics, this discrepancy arises solely from state-space quantization. In this paper, we quantify this discrepancy and ensure that policies synthesized on the discrete-space model satisfy the specification on the continuous-space system.}

{To account for the quantization mismatch with formal guarantees, symbolic control \citep{tabuada2009verification, pola2016symbolic} integrates non-deterministic finite transition systems into RL frameworks \citep{borri2023reinforcement}. By over-approximating the continuous reachable set and intersecting it with multiple cells, these methods bound the continuous-space Q-values between lower and upper Q-tables \citep{alaoui2024discretize}. Although sound, this over-approximation can make policy synthesis conservative. Tightening the bounds sufficiently to obtain useful policies may require much finer quantization \citep{alaoui2024discretize} and computationally intensive reachability analysis, thereby increasing offline computational cost and making tabular learning more difficult as the state dimension grows.}

{In this paper, we propose a two-level framework based on incremental input-to-state stability ($\delta$-ISS) that avoids non-deterministic abstractions. At the low level, we use established methods \citep{zamani2011backstepping, basu2025formally, basu2026neural, sangeerth2025controller, jagtap2017backstepping, zaker2025certified} to design a feedback controller that renders the continuous-space system $\delta$-ISS with respect to an external input. At a high level, tabular Q-learning is performed on a deterministic, discrete-state model of this closed-loop system, with the external input serving as the action. The learned policy is rolled out on the discrete-space model to obtain a sequence of external inputs, which is then applied open-loop to the continuous closed-loop system; feedback on the continuous-space system is provided entirely by the low-level $\delta$-ISS controller. Instead of refining the grid, we account for quantization by tightening the specification by a margin $\epsilon$ derived from the $\delta$-ISS bounds.}

{The main contributions of this paper are as follows:
\begin{enumerate}[label=(\roman*)]
    \item We derive a sufficient condition on the grid resolution under which, for the same sequence of external inputs, the continuous-space trajectory remains within $\epsilon$ of the discrete-space trajectory.
    \item Using this bound, we guarantee that the continuous-space system satisfies the original specification whenever the discrete-space model satisfies the corresponding $\epsilon$-modified specification.
    \item We bound the difference between the Q-value achieved on the continuous-space system and the Q-value predicted by the discrete-space model.
\end{enumerate}
We illustrate the approach through three {simulation-based} case studies: (i) an omnidirectional robot, (ii) a two-degree-of-freedom (2-DOF) helicopter, and (iii) an inverted pendulum.} The experiments provided are only illustrative and focus only on verifying a very specific theoretical result rather than a performance comparison with any neural network based deep-RL methods. 

\section{Preliminaries and Problem Formulation}

\label{system description subsection}
\textbf{Notations.} We denote the sets of non-negative integers, positive real numbers, and non-negative real numbers by $\mathbb{N}:=\{0,1,2,3,\dots\}$, $\mathbb{R}^+$, and $\mathbb{R}^+_0$, respectively. The absolute value of $x \in \mathbb{R}$ is denoted by $|x|$. The symbol $\mathbb{R}^n$ denotes the $n$-dimensional Euclidean space. Throughout this paper, the infinity norm of a vector $x \in \mathbb{R}^n$ is represented by $\lVert x\rVert$. A column vector $x \in \mathbb{R}^n$ is denoted by $x = [x_1; x_2; \cdots; x_n]$. A continuous function $\alpha:[0,a) \rightarrow [0, \infty)$ for some $a>0$ is said to belong to class $\mathcal{K}$ if it is strictly increasing and $\alpha(0)=0$. A continuous function $\alpha:[0,\infty)\rightarrow[0,\infty)$ is said to belong to class $\mathcal{K}_\infty$ if it is strictly increasing, $\alpha(0)=0$, and $\alpha(r)\rightarrow\infty$ as $r\rightarrow\infty$. A continuous function $\beta:\mathbb{R}^+_0\times\mathbb{R}^+_0\rightarrow\mathbb{R}^+_0$ belongs to class $\mathcal{KL}$ if, for a fixed $s$, $\beta(r,s) \in \mathcal{K}$ with respect to $r$, and for a fixed $r$, $\beta(r,s)$ is strictly decreasing with respect to $s$, \emph{i.e.,} $\beta(r,s)\rightarrow 0$ as $s\rightarrow\infty$. We use boldface symbols (\emph{e.g.,} $\boldsymbol{x}$) to denote trajectories or sequences, and plain symbols (\emph{e.g.,} $x \in X$) to denote a particular value $x$ in some space $X$. For any sequence $\boldsymbol{\phi}:\mathbb{N} \rightarrow \mathbb{R}^n$, we denote its supremum norm over time as $\lVert \boldsymbol{\phi} \rVert_{\infty}:=\sup\{\lVert \boldsymbol{\phi}(k) \rVert : k \in \mathbb{N}\}$. A ball (hypercube under the infinity norm) centered at $x \in \mathbb{R}^n$ with radius $\epsilon \in \mathbb{R}^+$ is defined as $\mathcal{B}(x,\epsilon):=\{z\in \mathbb{R}^n \mid \lVert z-x\rVert \leq \epsilon\}$. For a random variable $X$, $\mathbb{E}[X]$ denotes the expectation of $X$.

\subsection{Continuous-Space Model System Definition}
Consider an unknown, nonlinear, discrete-time continuous-space control system:
\begin{align}
    \label{eqn: open loop system}
    \Sigma: \boldsymbol{x}(k+1)=f^c(\boldsymbol{x}(k),\boldsymbol{u}(k)), \quad k \in \mathbb{N},
\end{align}
where $\boldsymbol{x}(k) \in \mathbb{R}^n$ is the measurable state and $\boldsymbol{u}(k) \in U \subseteq \mathbb{R}^m$ is the applied input at time instant $k\in \mathbb{N}$. The deterministic transition map $f^c: \mathbb{R}^n \times U \rightarrow \mathbb{R}^n$ is assumed to be unknown.

\subsection{Markov Decision Process (MDP)}\label{sec: MDP}
To synthesize a controller for $\Sigma$ using reinforcement learning, we frame the problem as a Markov Decision Process (MDP) \citep{sutton1998reinforcement}, defined by the tuple $\mathcal{M}=(\mathcal{S},\mathcal{A},\mathcal{P},r,\gamma)$.

The MDP state space spans the entire space, $\mathcal{S} := \mathbb{R}^n$. As most robotic applications operate in a compact domain, we partition the space $\mathcal{S}$ into a compact operating region $X \subset \mathbb{R}^n$ and an exterior region $X_{out} := \mathbb{R}^n \setminus X$. The action space matches the physical inputs, $\mathcal{A} := U$. Because $\Sigma$ is deterministic, the transition probability $\mathcal{P}(x^+ \mid x,u)$ reduces to a Dirac delta distribution centered at the physical transition $x^+ = f^c(x,u)$. Finally, $r: \mathcal{S} \times \mathcal{A} \rightarrow \mathbb{R}$ is the customized task reward function, and $\gamma \in (0,1)$ is the discount factor. The system $\Sigma$ \eqref{eqn: open loop system} can be represented as an MDP $\mathcal{M}:=(\mathbb{R}^n,U,\mathcal{P},r,\gamma)$. The ultimate objective is to learn a deterministic policy $\pi: \mathcal{S} \rightarrow \mathcal{A}$ that maximizes the cumulative expected reward. Since $f^c$ is unknown, the agent must learn the optimal policy solely by collecting continuous transition samples $(x, u, x^+)$ during system interaction.

\subsection{Why Tabular Q-learning?}
To synthesize policies for complex specifications, we employ tabular Q-learning \citep{watkins1989learning,sutton1998reinforcement}. {Unlike Model Predictive Control (MPC), which requires both a model of the system dynamics and online optimization to determine control actions}, and dynamic programming, which relies on a model of the system dynamics to compute optimal policies, Q-learning is a model-free, sample-based approach that learns an optimal policy through direct interaction with the environment, without requiring prior knowledge of the system dynamics. Under appropriate conditions, it can converge to the optimal policy.

While neural network approximations such as Deep Q-Networks (DQN) naturally handle continuous state spaces, we instead adopt \textit{tabular} Q-learning. Tabular Q-learning operates on finite, discrete spaces \citep{borkar2008stochastic}, which enables it to provide formal guarantees on convergence to an optimal policy. Applying this tabular framework to infinite continuous spaces makes state-space discretization strictly necessary. However, discretization introduces the curse of dimensionality \citep{powell2007approximate}. Tighter safety margins require finer grids, which exponentially increase the computational burden. 

To mitigate this burden, one must systematically determine the coarsest possible discretization (the largest allowable grid size) that still guarantees the continuous system \eqref{eqn: open loop system} will satisfy its specifications under a discretely synthesized policy. By establishing this exact threshold, we can fully exploit tabular Q-learning's formal convergence guarantees, yielding a verifiable alternative to DQN, which lacks such guarantees. To construct the state-space discretization required for tabular Q-learning, we now formally describe the discretization procedure for the state and input spaces of system $\Sigma$ \citep{pola2016symbolic}.

\subsection{Discrete-Space Model System Description}
{Given a compact state set $X \subset \mathbb{R}^n$ as in section~\ref{sec: MDP}, let $\llbracket X \rrbracket$ denote a finite set of representative points extracted from $X$. To account for trajectories exiting the compact domain, we define an auxiliary absorbing discrete state $\hat{x}_{out}$ corresponding to $X_{out}$. The complete discrete state set is then defined as $\hat{X} := \llbracket X \rrbracket \cup \{\hat{x}_{out}\}$. Using these sets, we define a quantization map $\Pi : \mathbb{R}^n \to \hat{X}$ which projects continuous states to their corresponding discrete representatives. Specifically, $\Pi(x) = \hat{x}_{out}$ for all $x \in X_{out}$, and $\Pi(x) = \hat{x} \in \llbracket X \rrbracket$ for all $x \in X$. With the mapping established, the quantization cell associated with each representative state $\hat{x} \in \llbracket X \rrbracket$ is explicitly defined as $\Phi(\hat{x}) := \{x \in \mathbb{R}^n \mid \Pi(x) = \hat{x}\}$, ensuring a complete partition $X \subseteq \bigcup_{\hat{x} \in \llbracket X \rrbracket} \Phi(\hat{x})$. For a user-defined grid resolution $w_{max}>0$, the representative points $\llbracket X \rrbracket$ are chosen such that the quantization error is bounded by $\| \Pi(x) - x \| \leq w_{max}$ for all $x \in X$. Similarly, we discretize the compact input set $U \subset \mathbb{R}^m$ into the finite input set $\hat{U} := \llbracket U \rrbracket$.}

{The corresponding discrete-space model $\hat{\Sigma}$ is formulated as a piecewise transition map:
\begin{align}
\label{eqn: open loop system discrete}
 \hat{\Sigma}: &\boldsymbol{\hat{x}}(k+1) = \hat{f}(\boldsymbol{\hat{x}}(k), \boldsymbol{\hat{u}}(k)) = \Pi \big( f^c(\boldsymbol{\hat{x}}(k),\boldsymbol{\hat{u}}(k)) \big)\nonumber \\
 &=
\begin{cases} 
f^c(\boldsymbol{\hat{x}}(k),\boldsymbol{\hat{u}}(k)) +\boldsymbol{w}(k), & \text{if } \boldsymbol{\hat{x}}(k) \in \llbracket X \rrbracket \\
\hat{x}_{out}, & \text{if } \boldsymbol{\hat{x}}(k) = \hat{x}_{out}, \forall \boldsymbol{\hat{u}}(k) \in \hat{U},
\end{cases}
\end{align}
where $\boldsymbol{\hat{x}}:\mathbb{N}\rightarrow \hat{X}$ and $\boldsymbol{\hat{u}}:\mathbb{N}\rightarrow \hat{U}$ denote the discrete state and input sequences. The term $\boldsymbol{w}(k) = \Pi \big( f^c(\boldsymbol{\hat{x}}(k),\boldsymbol{\hat{u}}(k))\big) - f^c(\boldsymbol{\hat{x}}(k),\boldsymbol{\hat{u}}(k))\in W$ represents a virtual disturbance bounded within $W$, where $W := \{w \in \mathbb{R}^n \mid \|w\| \leq w_{max}\}$. Since $f^c$ is unknown, the exact discrete transition map $\hat{f}$ in \eqref{eqn: open loop system discrete} is also unknown.} {The system state is reset for every $k\in \mathbb{N}$ to a representative state $\hat{\boldsymbol{x}}(k) \in \llbracket X \rrbracket$, the input $\hat{\boldsymbol{u}}(k)$ is applied for one time step, and the next discrete state $\hat{\boldsymbol{x}}(k+1)\in \llbracket X \rrbracket$ is obtained by evaluating the measured successor state $f^c(\hat{x}(k),\hat{\boldsymbol{u}}(k))$ through the known projection $\Pi$. Note that this measured successor $f^c(\hat{x}(k),\hat{\boldsymbol{u}}(k))$ is, in general, different from the state $\boldsymbol{x}(k+1)\in X$ of the continuous-space trajectory of \eqref{eqn: open loop system}.}

{\begin{remark}
\label{remark: grid}
While the generalized projection map $\Pi$ supports arbitrary spatial partitions, a standard practical implementation utilizes uniform hyper-rectangular grids. Given a grid resolution vector $\eta_x > 0$, the continuous space $X$ is partitioned into identical hyper-rectangles, with the finite representative states (denoted as $\llbracket X \rrbracket_{\eta_x}$) selected as their geometric centers. In this classical setup, the maximum quantization error is $w_{max} = \frac{1}{2}\|\eta_x\|$.
\end{remark}}

\subsection{Tabular Q-learning Formulation}
\label{subsec: qlearning_formulation}
To apply tabular Q-learning, we construct a discrete MDP $\hat{\mathcal{M}}=(\hat{X},\hat{U},{\mathcal{P}},r,\gamma)$ using the finite state and action discretizations defined in the previous subsection for $\hat{\Sigma}$. At each step $k \in \mathbb{N}$, observing the discrete state $\hat{x} \in \hat{X}$, the agent applies a discrete action $\hat{u} = \mu(\hat{x}) \in \hat{U}$ dictated by a policy $\mu: \hat{X} \rightarrow \hat{U}$. Because the discrete transition map $\hat{f}$ in \eqref{eqn: open loop system discrete} is deterministic yet analytically unknown, the transition probability distribution $\mathcal{P}(\cdot \mid \hat{x}, \hat{u})$ reduces to a Dirac delta distribution centered at the unknown next state $\hat{x}' = \hat{f}(\hat{x}, \hat{u})$. Finally, the agent receives a reward evaluated by $r: \hat{X} \times \hat{U} \rightarrow \mathbb{R}$.

For a state-action pair $(\hat{x},\hat{u})\in \hat{X} \times \hat{U}$, Q-learning seeks the optimal discrete policy $\mu^*: \hat{X} \rightarrow \hat{U}$ satisfying the Bellman optimality equation:
\begin{align*}
    Q_{\mu\hspace{-0.1em}^*\hspace{-0.15em}}(\hat{x},\hat{u})\hspace{-0.35em} =\hspace{-0.35em} \mathbb{E}[r(\hat{x},\hat{u}) \hspace{-0.25em}+\hspace{-0.25em} \gamma \hspace{-0.75em}\max_{\mu^*(\hat{x}')\in \hat{U}} \hspace{-0.65em}{Q_{\mu\hspace{-0.1em}^*\hspace{-0.15em}}(\hat{x}'\hspace{-0.2em},\hspace{-0.2em}\mu\hspace{-0.1em}^*\hspace{-0.15em}(\hat{x}'))} \hspace{-0.35em}\mid\hspace{-0.35em} \boldsymbol{\hat{x}}(0)\hspace{-0.4em}=\hspace{-0.4em}\hat{x},\hspace{-0.1em} \boldsymbol{\hat{u}}(0)\hspace{-0.4em}=\hspace{-0.4em}\hat{u}].
\end{align*}

Because $f^c$ (and consequently $\hat{f}$) is unknown, analytically computing these expectations is intractable. Instead, we use model-free tabular Q-learning \citep{watkins1989learning} to iteratively approximate them via system interactions (Algorithm~\ref{alg:q_learning}). From the optimal Q-values, the optimal policy $\mu^*$ is extracted.

\begin{algorithm}
\caption{Tabular Q-Learning Algorithm}\label{alg:q_learning}
\begin{algorithmic}[1]
\State Initialize Q-table $Q(\hat{x}, \hat{u})$ for all $\hat{x}\in \hat{X}$ and $\hat{u} \in \hat{U}$, and discount factor $\gamma$.
\State Define the discrete state space $\hat{X} := \llbracket X \rrbracket  \cup \{\hat{x}_{out}\}$ and input space $\hat{U} := \llbracket U \rrbracket$.\label{alg_step: space_init}
\For{each episode}
    \State Initialize the current state $\hat{x} \in \hat{X}$.
    \While{$\hat{x} \in \hat{X}$ and step $<$ max steps}
        \State Choose an action $\hat{u} \in \hat{U}$ based on the current state and exploration strategy (e.g., $\epsilon$-greedy).
        \State Apply the action to the environment and observe the reward $r(\hat{x}, \hat{u})$ and next state $\hat{x}'$.
        \State Update the Q-value for the current state-action pair using:\label{alg_step: eqn}
        \begin{equation*}
            Q(\hat{x}, \hat{u})\hspace{-0.25em} \leftarrow\hspace{-0.25em} Q(\hat{x}, \hat{u}) \hspace{-0.25em}+\hspace{-0.15em} \alpha \hspace{-0.25em}\left(\hspace{-0.25em} r(\hat{x}, \hat{u}) \hspace{-0.25em}+\hspace{-0.25em} \gamma \max_{\hat{u}'\in \hat{U}} Q(\hat{x}', \hat{u}') \hspace{-0.25em}-\hspace{-0.25em} Q(\hat{x}, \hat{u}) \hspace{-0.25em}\right)
        \end{equation*}
        \State Set the current state to the next state ($\hat{x} \leftarrow \hat{x}'$).
    \EndWhile
\EndFor
\State Extract the learned optimal discrete policy $\mu^*$ from the converged Q-value table.
\end{algorithmic}
\end{algorithm}

\subsection{Objective}
With the MDP framework established, we formalize the core problem addressed in this work:
\begin{tcolorbox}[problembox]
\begin{problem}
\label{Problem-1}
{Given an unknown continuous-space system $\Sigma$ \eqref{eqn: open loop system} subject to a mission specification $\phi$, synthesize a control policy via tabular Q-learning on a discrete-space model $\hat{\Sigma}$ \eqref{eqn: open loop system discrete} such that, upon transferring the learned policy to the continuous-space system $\Sigma$, the continuous space trajectory satisfies the specification $\phi$ within an $\epsilon$-bound with formal mathematical guarantees, for some $\epsilon > 0$.}
\end{problem}
\end{tcolorbox}

Since the tabular Q-learning method requires discrete spaces, coarse discretizations are computationally necessary. However, coarse discretizations also introduce severe transfer errors, leading to critical violations of $\phi$ in the continuous-space system. To bridge this gap and formally bound the control policy transfer error without requiring finer grids, we introduce a control architecture based on incremental input-to-state stability ($\delta$-ISS), which we explain next.

\section{Incremental Input-to-State Stability}
\label{sec:incremental_iss}

In this section, we introduce the notion of incremental input-to-state stability ($\delta$-ISS). We first consider the continuous-space system \eqref{eqn: open loop system} under a feedback controller $g: \mathbb{R}^n \times \Upsilon \rightarrow U$. The resulting closed-loop system is:
\begin{align}
    \label{eqn: closed loop system}
     \Sigma_g\hspace{-0.25em}:\hspace{-0.25em} \boldsymbol{x}(k\hspace{-0.25em}+\hspace{-0.25em}1)&\hspace{-0.25em}=\hspace{-0.25em}f^c(\boldsymbol{x}(k)\hspace{-0.15em},\hspace{-0.15em}g(\boldsymbol{x}(k)\hspace{-0.15em},\hspace{-0.15em}\boldsymbol{\upsilon}(k)))\hspace{-0.25em}=\hspace{-0.25em}f^{gc}(\boldsymbol{x}(k)\hspace{-0.15em},\hspace{-0.15em}\boldsymbol{\upsilon}(k)), 
\end{align}
where $\boldsymbol{\upsilon}:\mathbb{N}\rightarrow \Upsilon \subset \mathbb{R}^p$ is an external reference input sequence. The function $f^{gc}:\mathbb{R}^n \times \Upsilon \rightarrow \mathbb{R}^n$ represents the unknown closed-loop transition map. Let $\boldsymbol{x}^{gc}_{x_0 \boldsymbol{\upsilon}}(k)$ denote the solution trajectory from the initial condition $x_0 \in \mathbb{R}^n$ under input $\boldsymbol{\upsilon}$, at time instant $k\in \mathbb{N}$.

We now formally define the incremental input-to-state stability property for this closed-loop system.

\begin{definition}[Incremental Input-to-State Stability \citep{basu2025formally}]
\label{defn: del_iss}
A closed-loop system ${\Sigma}_{g}$ governed by \eqref{eqn: closed loop system} is said to be incrementally input-to-state stable ($\delta$-ISS) if there exist functions ${\beta} \in \mathcal{KL}$ and ${\lambda} \in \mathcal{K}_{\infty}$ such that, for any initial conditions ${x}_0,{y}_0 \in \mathbb{R}^n$ and any external input sequences $\boldsymbol{{\upsilon}}, \boldsymbol{{\upsilon}'}: \mathbb{N} \rightarrow {\Upsilon}$, the following inequality holds for all $k \in \mathbb{N}$:
\begin{align}
\label{eqn: delta_isps}
\lVert \boldsymbol{x}^{gc}_{{x}_0\boldsymbol{{\upsilon}}}(k) \hspace{-0.25em}-\hspace{-0.25em} \boldsymbol{x}^{gc}_{{y}_0\boldsymbol{{\upsilon}'}}(k) \rVert \hspace{-0.25em} \leq\hspace{-0.25em} {\beta}(\lVert {x}_0\hspace{-0.25em} -\hspace{-0.25em} {y}_0\rVert, k) \hspace{-0.25em}+\hspace{-0.25em} {\lambda}(\lVert \boldsymbol{{\upsilon}} \hspace{-0.25em}-\hspace{-0.25em} \boldsymbol{{\upsilon}'} \rVert_{\infty}).
\end{align}
\end{definition}

Sufficient conditions for ensuring the $\delta$-ISS property can be established through the existence of a $\delta$-ISS Lyapunov function.

\begin{definition}
\label{def: delta isps Lyapunov definition}
    For a control system ${\Sigma}_{g}$ with a closed-loop controller $g$ as defined in \eqref{eqn: closed loop system}, 
    a function $V:\mathbb{R}^n \times \mathbb{R}^n \rightarrow \mathbb{R}^+_{0}$ is a $\delta$-ISS Lyapunov function if there exist functions $\underline{\alpha},\Bar{\alpha},\sigma,\sigma_1 \in \mathcal{K}_{\infty}$, $\forall {x},{y} \in \mathbb{R}^n$ and $\forall {\upsilon}_1,{\upsilon}_2 \in \Upsilon$ such that:
    \begin{align}
    &\underline{\alpha}(\lVert {x}-{y} \rVert) \leq V({x},{y}) \leq \Bar{\alpha}(\lVert{x}-{y}\rVert), \label{cdtn: first lyapunov cdtn} \\
    &V(f^{gc}({x},{\upsilon}_1),f^{gc}({y},{\upsilon}_2))-V({x},{y}) \leq -\sigma(\lVert {x}-{y} \rVert)   +{\sigma}_1(\lVert {\upsilon}_1 - {\upsilon}_2 \rVert).\label{cdtn: second lyapunov cdtn}
\end{align}
\end{definition}

The relationship between this Lyapunov function and the incremental stability property is formalized in the following standard lemma.

\begin{lemma}[\citep{bayer2013discrete}]
\label{lemma: delta_iss_lyapunov_sufficiency_lemma}
If a system $\Sigma_g$ admits a $\delta$-ISS Lyapunov function satisfying Definition \ref{def: delta isps Lyapunov definition}, then the system is $\delta$-ISS with respect to the input trajectory $\boldsymbol{\upsilon}$.  
\end{lemma}

{One can synthesize a $\delta$-ISS controller $u := g(x,\upsilon)$ using the existing works for certain classes of systems under specific assumptions: for instance, via backstepping for systems in strict-feedback form with known dynamics \citep{zamani2011backstepping,jagtap2017backstepping}, via Gaussian processes for systems with unknown dynamics, yielding incremental input-to-state practical stability \citep{sangeerth2025controller}, and via data-driven formulations for polynomial systems \citep{zaker2025certified}. Notably, \citet{basu2025formally,basu2026neural} synthesize $\delta$-ISS controllers with formal guarantees for general nonlinear systems of the form $x(k+1) = f(x(k),u(k))$ with knowledge of the Lipschitz constant of this function $f$. Furthermore, some physical systems, such as DC motors \citep{11186986}, thermal networks \citep{swikir2019compositional}, and vehicular traffic models \citep{sadek2023compositional}, are inherently $\delta$-ISS, in which case the controller $g$ is not needed.}

With the $\delta$-ISS framework established, we formulate the corresponding closed-loop discrete-space model. To solve Problem \ref{Problem-1} and avoid the severe specification violations inherent to direct policy transfer, we avoid discretizing the physical input set $U$. Instead, the continuous input $u \in U$ computed by $g$ remains in continuous space, and we discretize only the external reference space $\Upsilon$. Applying a similar procedure, we discretize the external input set as $\hat{\Upsilon} := \llbracket \Upsilon\rrbracket$. The resulting closed-loop discrete-space model is expressed as:
\begin{align}
    \label{eqn: closed loop system discrete with disturbance}
    &\hat{\Sigma}_g:\hspace{-0.25em} \boldsymbol{\hat{x}}(k\hspace{-0.25em}+\hspace{-0.25em}1)\hspace{-0.25em} =\hspace{-0.25em} \hat{f}^g(\boldsymbol{\hat{x}}(k),\boldsymbol{\hat{\upsilon}}(k)) \hspace{-0.25em}=\hspace{-0.25em} f^{gd}(\boldsymbol{\hat{x}}(k),\boldsymbol{\hat{\upsilon}}(k),\boldsymbol{w}(k)) \\
    &= 
    \begin{cases}
    f^{gc}(\boldsymbol{\hat{x}}(k),\boldsymbol{\hat{\upsilon}}(k)) + \boldsymbol{w}(k), & \text{if } \boldsymbol{\hat{x}}(k) \in \llbracket X\rrbracket\\
    \hat{x}_{out}, & \text{if } \boldsymbol{\hat{x}}(k) = \hat{x}_{out}, \forall \boldsymbol{\hat{\upsilon}}(k) \in \hat{\Upsilon}
    \end{cases}\nonumber
\end{align}
where $f^{gc}(\boldsymbol{\hat{x}}(k),\boldsymbol{\hat{\upsilon}}(k)) = f^c(\boldsymbol{\hat{x}}(k), g(\boldsymbol{\hat{x}}(k),\boldsymbol{\hat{\upsilon}}(k)))$ and $\boldsymbol{\hat{\upsilon}}:\mathbb{N}\rightarrow \hat{\Upsilon}$ is the discrete external input sequence. The map $g$ directly uses the real-valued coordinates of $\boldsymbol{\hat{x}}(k)$ and $\boldsymbol{\hat{\upsilon}}(k)$ to compute the continuous control effort $u \in U$. For valid operating states, $\boldsymbol{w}(k) \in W$ denotes the virtual disturbance induced by the projection $\Pi$. We denote the corresponding solution trajectory of \eqref{eqn: closed loop system discrete with disturbance} at time instant $k\in \mathbb{N}$ from $\hat{x}_0 \in \hat{X}$ under $\boldsymbol{\hat{\upsilon}}$ as $\boldsymbol{x}^{gd}_{\hat{x}_0 \boldsymbol{\hat{\upsilon}}}(k)$.

Our method requires that the continuous system's incremental stability be preserved in the discrete abstraction. To prove this, we first show that if $\Sigma_g$ is $\delta$-ISS, its perturbed version remains $\delta$-ISS. 

\begin{lemma}
\label{lemma: real world delta iss}
Consider the continuous space closed-loop system $\Sigma_{g}$ given by $\boldsymbol{x}(k+1) = f^{gc}(\boldsymbol{x}(k), \boldsymbol{\upsilon}(k))$. If $\Sigma_{g}$ {admits a $\delta$-ISS Lyapunov function of the form $V(x,y)=\Tilde{V}(x-y)$ with respect to the external input sequence $\boldsymbol{\upsilon}$ (as given in Definition~\ref{def: delta isps Lyapunov definition}), where $\Tilde{V}$ is Lipschitz continuous}, then the perturbed continuous system $\boldsymbol{x}(k+1) = f^{gc}(\boldsymbol{x}(k), \boldsymbol{\upsilon}(k)) + \boldsymbol{w}(k)$ is $\delta$-ISS with respect to both the external input $\boldsymbol{\upsilon}$ and the additive disturbance $\boldsymbol{w}$.
\end{lemma}

\begin{proof}
Given that the nominal system $\Sigma_{g}$ admits a $\delta$-ISS Lyapunov function $V$, there exist functions $\underline{\alpha},\Bar{\alpha},\sigma,\sigma_1 \in \mathcal{K}_{\infty}$ such that $V$ satisfies \eqref{cdtn: first lyapunov cdtn} and \eqref{cdtn: second lyapunov cdtn} for all $x,y \in X$ and $\upsilon_1,\upsilon_2 \in \Upsilon$. Let the Lipschitz constant of $\Tilde{V}$ be $L>0$. 

Our goal is to prove that the perturbed system is also incrementally input-to-state stable. Evaluating the same Lyapunov function $V$ for the perturbed dynamics, the first Lyapunov condition \eqref{cdtn: first lyapunov cdtn} is trivially satisfied for all $x,y \in X$. Using \eqref{cdtn: second lyapunov cdtn}, the following holds for all $x,y \in X$, for all $\upsilon_1, \upsilon_2 \in \Upsilon$, and for all $w_1,w_2 \in W$:
    \begin{align}
    &V(f^{gc}(x,\upsilon_1)+w_1, f^{gc}(y,\upsilon_2)+w_2)\hspace{-0.25em}-\hspace{-0.25em}V(x,y)\nonumber\\&=\hspace{-0.25em}V\hspace{-0.05em}(\hspace{-0.05em}f^{gc}\hspace{-0.05em}(x\hspace{-0.05em},\hspace{-0.05em}\upsilon_1\hspace{-0.05em})\hspace{-0.25em}+\hspace{-0.25em}w_1\hspace{-0.05em},\hspace{-0.15em}f^{gc}\hspace{-0.05em}(\hspace{-0.05em}y\hspace{-0.05em},\hspace{-0.05em}\upsilon_2\hspace{-0.05em})\hspace{-0.25em}+\hspace{-0.25em}w_2\hspace{-0.05em})\hspace{-0.3em}-\hspace{-0.3em}V\hspace{-0.15em}(\hspace{-0.05em}f^{gc}\hspace{-0.05em}(\hspace{-0.05em}x\hspace{-0.05em},\hspace{-0.05em}\upsilon_1\hspace{-0.05em})\hspace{-0.05em},\hspace{-0.15em}f^{gc}\hspace{-0.05em}(\hspace{-0.05em}y\hspace{-0.05em},\hspace{-0.05em}\upsilon_2)) +V(f^{gc}(x,\upsilon_1),f^{gc}(y,\upsilon_2))-V(x,y)\nonumber\\
        & \leq -\sigma(\lVert x-y\rVert)+\sigma_1(\lVert \upsilon_1-\upsilon_2\rVert)+\Tilde{V}\hspace{-0.05em}(\hspace{-0.05em}f^{gc}\hspace{-0.15em}(\hspace{-0.05em}x\hspace{-0.05em},\hspace{-0.05em}\upsilon_1\hspace{-0.05em})\hspace{-0.25em}+\hspace{-0.25em}w_1\hspace{-0.35em}-\hspace{-0.35em}f^{gc}\hspace{-0.15em}(\hspace{-0.05em}y\hspace{-0.05em},\hspace{-0.05em}\upsilon_2\hspace{-0.05em})\hspace{-0.3em}-\hspace{-0.3em}w_2)\hspace{-0.25em}-\hspace{-0.25em}\Tilde{V}\hspace{-0.05em}(\hspace{-0.05em}f^{gc}\hspace{-0.15em}(\hspace{-0.05em}x\hspace{-0.05em},\hspace{-0.05em}\upsilon_1\hspace{-0.05em})\hspace{-0.25em}-\hspace{-0.25em}f^{gc}\hspace{-0.15em}(\hspace{-0.05em}y\hspace{-0.05em},\hspace{-0.05em}\upsilon_2))\nonumber\\
        &\leq -\sigma(\lVert x-y\rVert)+\sigma_1(\lVert \upsilon_1-\upsilon_2\rVert)+L \lVert f^{gc}(x,\upsilon_1)\hspace{-0.25em}+\hspace{-0.25em}w_1\hspace{-0.25em}-\hspace{-0.25em}f^{gc}(y,\upsilon_2)\hspace{-0.25em}-\hspace{-0.25em}w_2\hspace{-0.25em}-\hspace{-0.25em}f^{gc}(x,\upsilon_1)\hspace{-0.25em}+\hspace{-0.25em}f^{gc}(y,\upsilon_2) \rVert\nonumber\\&
       \leq -\sigma(\lVert x-y\rVert)+\sigma_1(\lVert \upsilon_1-\upsilon_2\rVert)+\sigma_2(\lVert w_1 -w_2 \rVert)\label{eqn: lyapunov_for_discrete_closed_loop},
    \end{align}
    where $\sigma, \sigma_1, \sigma_2\in \mathcal{K}_{\infty}$ with $\sigma_2(s):=Ls$, where $L$ is the Lipschitz constant of $\Tilde{V}$. Thus, $V$ satisfies the $\delta$-ISS Lyapunov conditions for the perturbed continuous system. This implies then the perturbed continuous system $\boldsymbol{x}(k+1) = f^{gc}(\boldsymbol{x}(k), \boldsymbol{\upsilon}(k)) + \boldsymbol{w}(k)$ is $\delta$-ISS with respect to both the external input $\boldsymbol{\upsilon}$ and the additive disturbance $\boldsymbol{w}$. 
\end{proof}

Because the discrete abstraction $\hat{\Sigma}_g$ in \eqref{eqn: closed loop system discrete with disturbance} is structurally identical to this perturbed continuous system for all $\hat{x} \in \llbracket X \rrbracket $, with the quantization error acting exactly as the bounded disturbance $w \in W$, it inherits this $\delta$-ISS property on its valid operating domain $X$. We leverage these properties in the next section to construct our solution.

\section{Proposed Solution}
\label{section: two stage controller}
Since tabular Q-learning inherently relies on finite, discrete spaces, policies directly transferred to continuous-space environments risk severe specification violations. To bridge this gap, we demonstrate that incremental input-to-state stability acts as a fundamental mechanism to bound this error with formal mathematical guarantees (Theorem~\ref{theorem: epsilon_closeness}). To achieve this, we adopt a two-stage control synthesis architecture (see Fig.~\ref{fig: schematic}): 

\begin{figure}
    \centering
    \includegraphics[width=0.6\linewidth, 
    trim={0 5.0cm 0 0}, 
    clip]{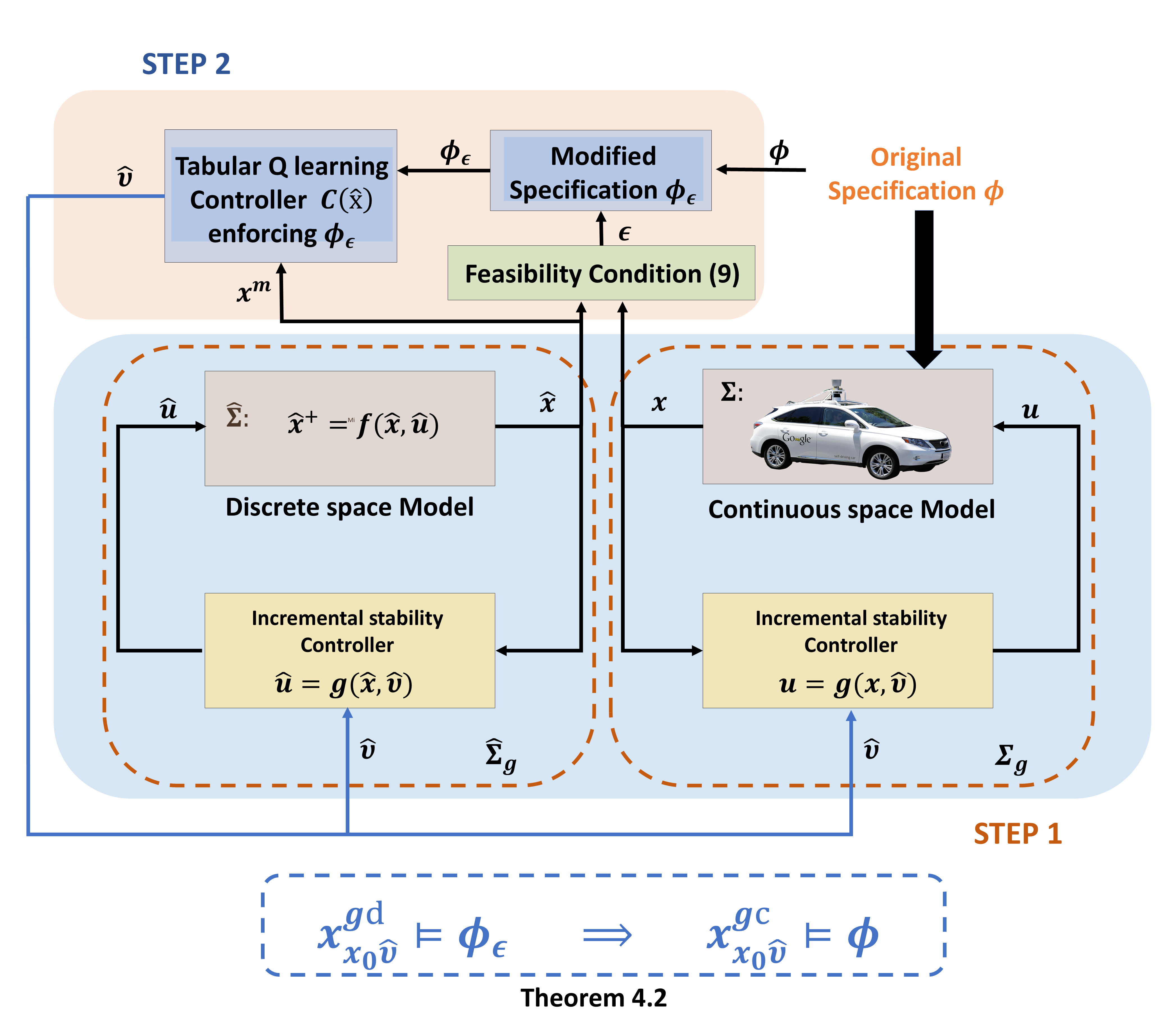}
    \caption{Hierarchical control architecture. The input sequence $\boldsymbol{\hat{\upsilon}}$ generated by $\pi^*$ on $\hat{\Sigma}_g$ is applied open loop to $\Sigma_g$; feedback on the continuous-space system is provided only by $g$.}
    \label{fig: schematic}
\end{figure}

\begin{enumerate}
    \item \textbf{Step 1 ($\delta$-ISS Stabilization):} We design a continuous feedback controller $u := g(x,\upsilon)$ that renders the continuous system ($\Sigma$) $\delta$-ISS. The same controller $g$ is applied to the discrete abstraction ($\hat{\Sigma}$), yielding the corresponding closed-loop models $\Sigma_{g}$ and $\hat{\Sigma}_{g}$.
    
    \item {\textbf{Step 2 (Mission Control Transfer):} Leveraging the trajectory-bounding property of $\delta$-ISS, we verify a feasibility criterion (see \eqref{eqn: epsilon theorem lyap condition}). Once this criterion is satisfied, a Q-learning policy $\pi^*$ is trained on the discrete-space model ($\hat{\Sigma}_{g}$) with the external input $\upsilon$ as the action. The policy $\pi^*$ is then rolled out to obtain an external input sequence $\boldsymbol{\hat{\upsilon}}$, which is applied open loop to the continuous closed-loop system ($\Sigma_{g}$). The only feedback acting on the continuous-space system is the low-level controller $g$, which keeps the continuous trajectory within $\epsilon$ of the discrete trajectory.}
\end{enumerate}

Assuming full-state feedback is available, the application of $g$ fundamentally alters the system's structure. As established in Lemma~\ref{lemma: real world delta iss}, $\hat{\Sigma}_{g}$ is $\delta$-ISS with respect to both the new external input $\boldsymbol{\upsilon}$ and the virtual disturbance $\boldsymbol{w}$. 

Because the system is now driven by the external input sequence $\boldsymbol{\upsilon}$ rather than the raw input $\boldsymbol{u}$, the Q-learning formulation (Section~\ref{subsec: qlearning_formulation}) must be modified. The RL agent no longer learns a policy $\mu^*$ over the internal input space $\hat{U}$; instead, it learns an optimal policy $\pi^* : \hat{X} \to \hat{\Upsilon}$. For a given state-action pair $(\hat{x},\hat{\upsilon})\in \hat{X} \times \hat{\Upsilon}$, the Q-value under $\pi^*$ is redefined as: 
\begin{align*}
    Q_{{\pi}\hspace{-0.1em}^*\hspace{-0.15em}}(\hat{x},\hat{\upsilon})\hspace{-0.35em} =\hspace{-0.35em} \mathbb{E}[r(\hat{x},\hat{\upsilon}) \hspace{-0.25em}+\hspace{-0.25em} \gamma \hspace{-0.75em}\max_{{\pi}^*(\hat{x}')\in \hat{\Upsilon}} \hspace{-0.65em}{Q_{{\pi}\hspace{-0.1em}^*\hspace{-0.15em}}(\hat{x}'\hspace{-0.2em},\hspace{-0.2em}{\pi}\hspace{-0.1em}^*\hspace{-0.15em}(\hat{x}'))} \hspace{-0.35em}\mid\hspace{-0.35em} \boldsymbol{\hat{x}}(0)\hspace{-0.4em}=\hspace{-0.4em}\hat{x},\hspace{-0.1em} \boldsymbol{\hat{\upsilon}}(0)\hspace{-0.4em}=\hspace{-0.4em}\hat{\upsilon}].
\end{align*}
The standard Q-learning updates (Algorithm~\ref{alg:q_learning}) remain structurally identical, but action selection and value updates are performed exclusively using actions $\hat{\upsilon} \in \hat{\Upsilon}$. By executing Algorithm~\ref{alg:q_learning} on this closed-loop discrete model, we extract an optimal external input sequence. 

Now, since the continuous model $\Sigma_{g}$ is $\delta$-ISS with respect to $\boldsymbol{\upsilon}$, and the discrete model $\hat{\Sigma}_{g}$ is $\delta$-ISS with respect to both $\boldsymbol{\upsilon}$ and $\boldsymbol{w}$, we can establish a strict mathematical bound on the difference between their trajectories when subjected to identical external commands, as demonstrated next.

\subsection{One-Step Error Bound}
In this subsection, we bound the single-step trajectory difference between the continuous-space and discrete-space models under identical inputs.

\begin{theorem}
\label{theorem: epsilon theorem 1}
Consider the $\delta$-ISS closed-loop systems $\Sigma_{g}$ \eqref{eqn: closed loop system} and $\hat{\Sigma}_{g}$ \eqref{eqn: closed loop system discrete with disturbance}. Let $V$ represent a $\delta$-ISS Lyapunov function for $\hat{\Sigma}_{g}$, defined by class $\mathcal{K}_{\infty}$ functions $\underline{\alpha}, \bar{\alpha}, \sigma, \sigma_1, \sigma_2$ as outlined in \eqref{eqn: lyapunov_for_discrete_closed_loop}, with $(\bar{\alpha}-\sigma)\in \mathcal{K}$. For a user-defined parameter $w_{max}>0$, we choose an $\epsilon>0$ such that the following feasibility condition is satisfied:
\begin{align}
\label{eqn: epsilon theorem lyap condition}
\underline{\alpha}^{-1} \Big( (\bar{\alpha}- \sigma)(\epsilon) + \sigma_2(w_{max}) \Big) \leq \epsilon.
\end{align}
If the current states $x \in X$ and $\hat{x} \in \llbracket X \rrbracket $ of $\Sigma_{g}$ and $\hat{\Sigma}_{g}$ satisfy $\lVert x-\hat{x} \rVert \leq \epsilon$, then for any applied discrete external input $\hat{\upsilon} \in \hat{\Upsilon}$ and quantization disturbance $w \in W$, the one-step transition is bounded as:
\begin{align}
\lVert f^{gc}(x,\hat{\upsilon}) - f^{gd}(\hat{x},\hat{\upsilon},w) \rVert \leq \epsilon.
\end{align}
\end{theorem}
\begin{proof}
Assume $x \in X$ and $\hat{x} \in \llbracket X \rrbracket $ are the current states of $\Sigma_{g}$ and $\hat{\Sigma}_{g}$, respectively, strictly satisfying $\lVert x-\hat{x} \rVert \leq \epsilon$. According to the $\delta$-ISS Lyapunov condition for $\hat{\Sigma}_{g}$ (Definition~\ref{def: delta isps Lyapunov definition}):
\begin{align}
 & V(f^{gc}(x, \hat{\upsilon}), f^{gd}(\hat{x}, \hat{\upsilon},w) ) =V(f^{gd}(x, \hat{\upsilon}, 0), f^{gd}(\hat{x}, \hat{\upsilon},w) )\nonumber \\
&\leq V(x, \hat{x}) - \sigma(\lVert x-\hat{x} \rVert) + \sigma_1(\lVert \hat{\upsilon} - \hat{\upsilon} \rVert) + \sigma_2(\lVert 0-w \rVert) \nonumber \\
&\leq V(x, \hat{x}) - \sigma(\lVert x-\hat{x} \rVert) + \sigma_2(\lVert w \rVert). \label{eq:proof-V-bound}
\end{align}
Invoking property \eqref{cdtn: first lyapunov cdtn} and $(\bar{\alpha}-\sigma)\in \mathcal{K}$, we obtain:
\begin{align*}
&\underline{\alpha}(\lVert f^{gc}(x, \hat{\upsilon})\hspace{-0.1em}-\hspace{-0.1em} f^{gd}(\hat{x}, \hat{\upsilon},w) \rVert) \leq V(f^{gc}(x, \hat{\upsilon}), f^{gd}(\hat{x}, \hat{\upsilon},w)) \\
&\leq (\bar{\alpha}- \sigma)(\lVert x-\hat{x} \rVert)  + \sigma_2(w_{max}) \leq (\bar{\alpha}\hspace{-0.1em}- \hspace{-0.1em}\sigma)(\epsilon) \hspace{-0.1em}+\hspace{-0.1em} \sigma_2(w_{max}).
\end{align*}
Applying the inverse function $\underline{\alpha}^{-1}$ to both sides yields:
\begin{align*}
\lVert f^{gc}(x, \hat{\upsilon})\hspace{-0.1em}-\hspace{-0.1em} f^{gd}(\hat{x}, \hat{\upsilon},w) \rVert \hspace{-0.1em}\leq\hspace{-0.1em} \underline{\alpha}^{-1}\hspace{-0.2em} \left( (\bar{\alpha}\hspace{-0.1em}-\hspace{-0.1em} \sigma)(\epsilon)\hspace{-0.1em} +\hspace{-0.1em} \sigma_2(w_{max}) \right).
\end{align*}
Given the feasibility condition \eqref{eqn: epsilon theorem lyap condition}, it directly follows that
$\lVert f^{gc}(x, \hat{\upsilon})- f^{gd}(\hat{x}, \hat{\upsilon},w) \rVert \leq \epsilon$. This concludes the proof.
\end{proof}

{\begin{remark}
    The difference-based structural choice of Lyapunov functions is well supported in the literature, see, e.g., \citep{zamani2017towards,van2026incremental,zamani2011backstepping,sangeerth2025controller,jagtap2017backstepping}. If the Lyapunov function is not of the form $V(x,y):=\Tilde{V}(x-y)$, the method remains valid; in that case, the Lyapunov condition renders the discrete space system incrementally input-to-state practically stable \citep{sangeerth2025controller}. The resulting Lyapunov bound is $V(f^{gc}(x,\upsilon_1)+w_1,f^{gc}(y,\upsilon_2)+w_2)-V(x,y) \leq -\sigma(\lVert x-y \rVert)   +{\sigma}_1(\lVert {\upsilon}_1 - {\upsilon}_2 \rVert)+\sigma_2(\sqrt{\lVert w_1\rVert^2 + \lVert w_2\rVert^2})$, where $\sigma_2(s):=Ls$, with $L$ being the Lipschitz constant of $V(x,y)$. Even in that case, the derivation in {\eqref{eq:proof-V-bound}} retains the same form $V(f^{gc}(x,\hat{\upsilon}),f^{gd}(\hat{x},\hat{\upsilon},w)) \leq V(x,\hat{x})-\sigma(\lVert x-\hat{x} \rVert)   +\sigma_2(\sqrt{0^2+\lVert w\rVert^2})$. 
\end{remark}}

\begin{remark}
{Our method applies only to incrementally stabilizable systems; it is not applicable to systems that are not incrementally stabilizable, such as certain hybrid or time-delay systems.} It is also worth noting that if the original continuous-space system $\Sigma$ is inherently $\delta$-ISS with respect to its input $\boldsymbol{u}$ (such as DC motors \citep{11186986}, thermal networks \citep{swikir2019compositional}, and vehicular traffic models \citep{sadek2023compositional}), Step 1 of the proposed architecture can theoretically be bypassed. In such scenarios, the Q-learning synthesis could be performed directly on the original discrete input space $\hat{U}$. However, Step 2 remains mandatory; the feasibility condition \eqref{eqn: epsilon theorem lyap condition} established in Theorem~\ref{theorem: epsilon theorem 1} must still be verified to guarantee the $\epsilon$-closeness of the trajectories. Furthermore, even for systems that possess inherent $\delta$-ISS properties, the application of a well-designed internal feedback controller $g$ can actively increase the contraction rate of the system, thereby yielding a significantly tighter $\epsilon$-bound for a given grid resolution $w_{max}$. For this reason, we maintain the generalized closed-loop formulation ($\Sigma_g$ and $\hat{\Sigma}_g$) throughout this paper. 
\end{remark}

Relying on this one-step difference bound, the subsequent subsection demonstrates that the complete trajectories of the continuous and discrete models remain $\epsilon$-close over an entire operational episode.

\subsection{Trajectory Closeness}
Building on the established bounds, we present the core theorem of this framework, which guarantees that the trajectory of the continuous-space model remains strictly bounded near the discrete model's state sequence for all time steps.

\begin{theorem}
\label{theorem: epsilon_closeness}
Consider the $\delta$-ISS closed-loop models $\Sigma_{g}$ \eqref{eqn: closed loop system} and $\hat{\Sigma}_{g}$ \eqref{eqn: closed loop system discrete with disturbance}. Let an optimal policy $\pi^*: \hat{X} \rightarrow \hat{\Upsilon}$, synthesized via tabular Q-learning (Algorithm~\ref{alg:q_learning}) on $\hat{\Sigma}_{g}$, generate an external input sequence $\boldsymbol{\hat{\upsilon}}_{\hat{x}_0}$ from an initial state $\hat{x}_0 \in \llbracket X \rrbracket $ to satisfy a mission specification. Choose $\epsilon > 0$ such that the feasibility condition \eqref{eqn: epsilon theorem lyap condition} holds for the user-defined grid resolution $w_{max}$. If the continuous-space system $\Sigma_g$ is initialized from a state $x_0 \in X$ satisfying $\lVert x_0 - \hat{x}_0 \rVert \leq \epsilon$, then its resulting trajectory $\boldsymbol{x}^{gc}_{x_0\boldsymbol{\hat{\upsilon}}_{\hat{x}_0}}$ maintains $\epsilon$-closeness to the discrete-space trajectory $\boldsymbol{x}^{gd}_{\hat{x}_0\boldsymbol{\hat{\upsilon}}_{\hat{x}_0}}$ for all $k \in \mathbb{N}$.
\end{theorem}

\begin{proof}
Let the trained policy $\pi^*$ generate the input sequence $\boldsymbol{\hat{\upsilon}}_{\hat{x}_0}$ from the initial condition $\hat{x}_0\in \llbracket X \rrbracket $, yielding the discrete system trajectory $\boldsymbol{x}^{gd}_{\hat{x}_0\boldsymbol{\hat{\upsilon}}_{\hat{x}_0}}$. Assume the continuous system ${\Sigma}_g$ starts from $x_0 \in X$ such that $\lVert x_0 - \hat{x}_0 \rVert \leq \epsilon$, where $\epsilon$ satisfies \eqref{eqn: epsilon theorem lyap condition}. Because both closed-loop systems are subjected to the same external input sequence $\boldsymbol{\hat{\upsilon}}_{\hat{x}_0}$, we apply the one-step bound from Theorem~\ref{theorem: epsilon theorem 1} inductively. It directly follows that the difference between the resulting trajectories remains uniformly bounded for all $k\in\mathbb{N}$, i.e., $\lVert \boldsymbol{x}^{gc}_{{x}_0\boldsymbol{\hat{\upsilon}}_{\hat{x}_0}}(k) - \boldsymbol{x}^{gd}_{\hat{x}_0\boldsymbol{\hat{\upsilon}}_{\hat{x}_0}}(k) \rVert \leq \epsilon$.
This completes the proof.
\end{proof}
{Note that $\pi^*$ is not evaluated on the continuous-space system. Both $\Sigma_g$ and $\hat{\Sigma}_g$ receive the same input sequence $\boldsymbol{\hat{\upsilon}}_{\hat{x}_0}$, generated by rolling out $\pi^*$ on $\hat{\Sigma}_g$.}

\subsection{{Q-value gap with the transferred input sequence}}
{While Theorem 4.4 guarantees trajectory closeness, we now bound the difference between the Q-value achieved on the continuous-space system and the one predicted by the discrete-space model.} We introduce the following assumption to bound this difference using the reward's Lipschitz continuity.

\begin{assumption}
\label{assum: lipschitz reward}
The reward function {$r: {X} \times \Upsilon \rightarrow \mathbb{R}$} is globally bounded and deterministic. Moreover, it is Lipschitz continuous in the state, i.e., there exists a positive constant $L_r$ such that for all $x, y \in X$ and $\hat{\upsilon} \in \hat{\Upsilon}$, the reward function satisfies:
\begin{align*}
    | r(x, \hat{\upsilon}) - r(y, \hat{\upsilon}) | \leq L_r \| x - y \|.
\end{align*}
\end{assumption}

We now bound the discrepancy between the optimal Q-value computed by the discrete-space model and the true Q-value experienced by the continuous-space system.

\begin{theorem}
\label{theorem: policy optimality transfer}
Consider systems $\Sigma_g$ and $\hat{\Sigma}_g$. Let Assumption~\ref{assum: lipschitz reward} hold. Let $\boldsymbol{\hat{\upsilon}}_{\hat{x}_0}$ be the action sequence generated by the optimal policy map ${\pi}^*$ on the discrete model, starting from $\hat{x}_0 \in \hat{X}$. Let $Q^{gd}_{{\pi}^*}(\hat{x}_0, \boldsymbol{\hat{\upsilon}}_{\hat{x}_0}(0))$ represent the optimal Q-value learned on the discrete model, and $Q^{gc}_{{\pi}^*}(x_0, \boldsymbol{\hat{\upsilon}}_{\hat{x}_0}(0))$ represent the true Q-value of the continuous model initialized at $x_0 \in X$ under the same policy $\pi^*$. For the selected $\epsilon>0$ satisfying \eqref{eqn: epsilon theorem lyap condition}, and for any initial conditions satisfying $\lVert \hat{x}_0 - x_0 \rVert \leq \epsilon$, {the difference in Q-values satisfies:}
\begin{align*}
\sup_{\substack{x_0\in X, \hat{x}_0 \in \hat{X} \\ \|x_0 - \hat{x}_0\| \leq \epsilon}} \hspace{-0.95em}\Big| Q^{gc}_{{\pi}^*}(x_0, \boldsymbol{\hat{\upsilon}}_{\hat{x}_0}(0)) \hspace{-0.25em}-\hspace{-0.25em} Q^{gd}_{{\pi}^*}(\hat{x}_0, \boldsymbol{\hat{\upsilon}}_{\hat{x}_0}(0)) \Big| \hspace{-0.25em}\leq\hspace{-0.25em} \frac{L_r \epsilon}{1 - \gamma},
\end{align*}
where $\gamma \in (0,1)$ is the discount factor and $L_r$ is the Lipschitz constant of the reward function with respect to the state variable.
\end{theorem}

\begin{proof}
Let $\boldsymbol{\hat{\upsilon}}_{\hat{x}_0}(0):=\hat{\upsilon}\in \hat{\Upsilon}$. The total accumulated Q-values are computed as the discounted sum of instantaneous rewards:
\begin{align*}
    &Q^{gc}_{{\pi}^*}(x_0,\boldsymbol{\hat{\upsilon}}_{\hat{x}_0}(0)) =\mathbb{E}\bigg[ \sum_{k=0}^{\infty} \gamma^k r(\boldsymbol{x}^{gc}_{x_0\boldsymbol{\hat{\upsilon}}_{\hat{x}_0}}(k), \boldsymbol{\hat{\upsilon}}_{\hat{x}_0}(k)) |\boldsymbol{x}(0)=x_0,\boldsymbol{\upsilon}(0)=\hat{\upsilon}\bigg], \\
    &Q^{gd}_{{\pi}^*}(\hat{x}_0, \boldsymbol{\hat{\upsilon}}_{\hat{x}_0}(0)) =\mathbb{E}\bigg[ \sum_{k=0}^{\infty} \gamma^k r(\boldsymbol{x}^{gd}_{\hat{x}_0\boldsymbol{\hat{\upsilon}}_{\hat{x}_0}}(k),\boldsymbol{\hat{\upsilon}}_{\hat{x}_0}(k))|\boldsymbol{x}(0)=\hat{x}_0,\boldsymbol{\upsilon}(0)=\hat{\upsilon}\bigg].
\end{align*}
Since both the rewards and system transitions are deterministic, the expectations reduce to direct summations: $Q^{gc}_{{\pi}^*}(x_0, \boldsymbol{\hat{\upsilon}}_{\hat{x}_0}(0)) = \sum_{k=0}^{\infty} \gamma^k r(\boldsymbol{x}^{gc}_{x_0\boldsymbol{\hat{\upsilon}}_{\hat{x}_0}}(k), \boldsymbol{\hat{\upsilon}}_{\hat{x}_0}(k))$ and $Q^{gd}_{{\pi}^*}(\hat{x}_0, \boldsymbol{\hat{\upsilon}}_{\hat{x}_0}(0)) = \sum_{k=0}^{\infty} \gamma^k r(\boldsymbol{x}^{gd}_{\hat{x}_0\boldsymbol{\hat{\upsilon}}_{\hat{x}_0}}(k), \boldsymbol{\hat{\upsilon}}_{\hat{x}_0}(k)).$ Subtracting the values yields: 
\begin{align}
    &| Q^{gc}_{{\pi}^*}(x_0, \boldsymbol{\hat{\upsilon}}_{\hat{x}_0}(0)) - Q^{gd}_{{\pi}^*}(\hat{x}_0, \boldsymbol{\hat{\upsilon}}_{\hat{x}_0}(0)) | \nonumber \\
    &\leq\hspace{-0.25em} \sum_{k=0}^{\infty} \hspace{-0.5em}\gamma^k \Big| r(\boldsymbol{x}^{gc}_{x_0\boldsymbol{\hat{\upsilon}}_{\hat{x}_0}}\hspace{-0.5em}(k), \boldsymbol{\hat{\upsilon}}_{\hat{x}_0}(k)) \hspace{-0.25em}-\hspace{-0.25em} r(\boldsymbol{x}^{gd}_{\hat{x}_0\boldsymbol{\hat{\upsilon}}_{\hat{x}_0}}\hspace{-0.5em}(k), \boldsymbol{\hat{\upsilon}}_{\hat{x}_0}(k)) \Big|. \label{eqn: value difference triangle}
\end{align}
Because both trajectories remain inside the non-terminal space $X$ prior to episode termination, we apply the Lipschitz continuity property (Assumption~\ref{assum: lipschitz reward}) and obtain, for all $k\in \mathbb{N}$, $\Big| r(\boldsymbol{x}^{gc}_{x_0\boldsymbol{\hat{\upsilon}}_{\hat{x}_0}}(k), \boldsymbol{\hat{\upsilon}}_{\hat{x}_0}(k)) - r(\boldsymbol{x}^{gd}_{\hat{x}_0\boldsymbol{\hat{\upsilon}}_{\hat{x}_0}}(k), \boldsymbol{\hat{\upsilon}}_{\hat{x}_0}(k)) \Big|\leq L_r \big\lVert \boldsymbol{x}^{gc}_{x_0\boldsymbol{\hat{\upsilon}}_{\hat{x}_0}}(k) - \boldsymbol{x}^{gd}_{\hat{x}_0\boldsymbol{\hat{\upsilon}}_{\hat{x}_0}}(k) \big\rVert.$ As per Theorem~\ref{theorem: epsilon_closeness}, the $\delta$-ISS controller ensures, for all $k \in \mathbb{N}$, that $\big\lVert \boldsymbol{x}^{gc}_{x_0\boldsymbol{\hat{\upsilon}}_{\hat{x}_0}}(k) - \boldsymbol{x}^{gd}_{\hat{x}_0\boldsymbol{\hat{\upsilon}}_{\hat{x}_0}}(k) \big\rVert \leq \epsilon.$ Inserting this into \eqref{eqn: value difference triangle} gives:
\begin{align*}
    | Q^{gc}_{{\pi}^*}(x_0, \boldsymbol{\hat{\upsilon}}_{\hat{x}_0}(0)) \hspace{-0.2em}-\hspace{-0.2em} Q^{gd}_{{\pi}^*}(\hat{x}_0, \boldsymbol{\hat{\upsilon}}_{\hat{x}_0}(0)) |  \hspace{-0.2em}\leq \hspace{-0.5em} \hspace{-0.2em} \sum_{k=0}^{\infty}\hspace{-0.2em} \gamma^k L_r \epsilon\leq\hspace{-0.25em} \frac{L_r \epsilon}{1 - \gamma}.
\end{align*}
Because this discrepancy is bounded by a constant dependent on $\epsilon$, the bound holds uniformly over all such initial conditions across the entire domain:
\begin{align*}
  \sup_{\substack{x_0\in X, \hat{x}_0 \in \hat{X} \\ \|x_0 - \hat{x}_0\| \leq \epsilon}} \hspace{-0.95em}\Big| Q^{gc}_{{\pi}^*}(x_0, \boldsymbol{\hat{\upsilon}}_{\hat{x}_0}(0)) \hspace{-0.25em}-\hspace{-0.25em} Q^{gd}_{{\pi}^*}(\hat{x}_0, \boldsymbol{\hat{\upsilon}}_{\hat{x}_0}(0)) \Big| \hspace{-0.25em}\leq\hspace{-0.25em} \frac{L_r \epsilon}{1 - \gamma}.
\end{align*}
{Therefore, the Q-value achieved on the continuous-space system is within $\mathcal{O}(\epsilon)$ of the value predicted by the discrete-space model.}
\end{proof}

\section{Policy Transfer and Goal Satisfaction}

While Theorem~\ref{theorem: epsilon_closeness} guarantees that the trajectories of $\Sigma_g$ and $\hat{\Sigma}_g$ remain bounded within an $\epsilon$-radius, Q-learning is ultimately tasked with satisfying complex mission goals. Guaranteeing mere $\epsilon$-closeness is insufficient, and the mission success itself must be formally verified in the continuous domain. Fundamental robotics tasks can be broadly categorized as either stability problems or temporal reach-avoid-stay (TRAS) specifications. Below, we provide formal mathematical guarantees that both specification classes are satisfied upon policy transfer. 

\subsection{Q-learning for Stability}
In this subsection, we show that if the tabular Q-learning controller stabilizes the discrete-space model, the continuous-space system is guaranteed to achieve practical stability \citep{ISpS} around the target equilibrium.

\begin{theorem}
\label{theorem: stability_specification_transfer}
Consider the $\delta$-ISS closed-loop models $\Sigma_{g}$ \eqref{eqn: closed loop system} and $\hat{\Sigma}_{g}$ \eqref{eqn: closed loop system discrete with disturbance}. Let an optimal policy ${\pi}^*:\hat{X} \rightarrow \hat{\Upsilon}$, synthesized via tabular Q-learning (Algorithm~\ref{alg:q_learning}), achieve stability of $\hat{\Sigma}_g$ by driving its trajectory to a terminal invariant equilibrium set $\hat{X}_{eq} \subset \llbracket X \rrbracket$, generating an input sequence $\boldsymbol{\hat{\upsilon}}_{\hat{x}_0}$ from the initial state $\hat{x}_0\in \hat{X}$. For some $\epsilon>0$ satisfying the conditions of Theorem~\ref{theorem: epsilon_closeness}, applying the identical external control sequence $\boldsymbol{\hat{\upsilon}}_{\hat{x}_0}$ to the continuous closed-loop system $\Sigma_g$ initialized from $x_0 \in X$ (where $\lVert x_0-\hat{x}_0 \rVert \leq \epsilon$) guarantees that the continuous trajectory $\boldsymbol{x}^{gc}_{x_0\boldsymbol{\hat{\upsilon}}_{\hat{x}_0}}(k)$ converges to, and remains indefinitely within, an $\epsilon$-neighborhood of the equilibrium set $\hat{X}_{eq}$ for all $k\geq K$, for some $K>0$.
\end{theorem}

\begin{proof}
    See Appendix Section~\ref{proof: stability_specification_theorem_proof}
\end{proof}

In the next subsection, we extend this framework to guarantee satisfaction of the specification for TRAS navigation tasks.

\subsection{Q-learning for Reach-Avoid-Stay Specifications}
Let ${\Sigma}$ \eqref{eqn: open loop system} be subject to a TRAS specification, expressed as the Metric Interval Temporal Logic (MITL) formula \citep{karaman2008vehicle}:
\begin{align}
    \phi:  X_0 \rightarrow \Diamond_{[a,b]_\mathbb{N}} T \wedge \Box_{[c,d]_\mathbb{N} } \neg O \wedge \Box_{[0,t_c]_\mathbb{N}} X,
    \label{eqn: original_specification}
\end{align}
where $\Diamond$ and $\Box$ denote \emph{eventually} and \emph{always} \citep{tabuada2009verification}: trajectories starting in $X_0$ must reach the target $T \subset X$ within $[a,b]$, avoid the unsafe set $O \subset X$ over $[c,d]$, and remain in $X$ over $[0,t_c]$. To guarantee that the continuous system ${\Sigma}$ satisfies $\phi$, we geometrically modify the specification by the spatial tracking bound $\epsilon$ (derived in Theorem~\ref{theorem: epsilon theorem 1}):
\begin{align}
    \phi_\epsilon: X_0 \rightarrow \Diamond_{[a,b]_\mathbb{N} } T_{\epsilon} \wedge \Box_{[c,d]_\mathbb{N} } \neg O_{\epsilon}\wedge \Box_{[0,t_c]_\mathbb{N} }X_\epsilon,
    \label{eqn: modified_specification}
\end{align}
where $T_{\epsilon}:=\{ x \in T \mid \mathcal{B}(x,\epsilon) \subseteq T \}$, $X_\epsilon:=\{x \in X \mid \mathcal{B}(x,\epsilon) \subseteq X\}$, and $O_{\epsilon}:=\{x\in \mathbb{R}^n \mid \exists x' \in O,\ \lVert x-x' \rVert \leq \epsilon\}$. In practice, the feasibility of this modified specification depends on the discretization parameter ($w_{max}$). A finer grid reduces the required margin $\epsilon$, making a feasible path more likely, but simultaneously increases the computational convergence time of the Q-learning algorithm. 

\begin{theorem}
\label{theorem: ras_specification_transfer}
Consider the $\delta$-ISS closed-loop models $\Sigma_{g}$ \eqref{eqn: closed loop system} and $\hat{\Sigma}_{g}$ \eqref{eqn: closed loop system discrete with disturbance} subject to the TRAS specification \eqref{eqn: original_specification}. Let an optimal policy ${\pi}^*:\hat{X} \rightarrow \hat{\Upsilon}$, synthesized via tabular Q-learning (Algorithm~\ref{alg:q_learning}) on $\hat{\Sigma}_{g}$, successfully satisfy the modified specification \eqref{eqn: modified_specification} by generating a discrete action sequence $\boldsymbol{\hat{\upsilon}}_{\hat{x}_0}$ from an initial state $\hat{x}_0\in \llbracket X \rrbracket$. For some $\epsilon>0$ satisfying the conditions of Theorem~\ref{theorem: epsilon_closeness}, applying the same control sequence $\boldsymbol{\hat{\upsilon}}_{\hat{x}_0}$ to the continuous system $\Sigma_g$ starting from an initial state $x_0\in X$ (where $\lVert x_0-\hat{x}_0\rVert \leq \epsilon$) guarantees that the continuous trajectory $\boldsymbol{x}^{gc}_{x_0\boldsymbol{\hat{\upsilon}}_{\hat{x}_0}}$ satisfies the original specification \eqref{eqn: original_specification}.
\end{theorem}
\begin{proof}
    See Appendix Section~\ref{proof: ras_specification_theorem_proof}
\end{proof}

{\begin{remark}
\label{remark: scalability}
Since the proposed method relies on tabular Q-learning, it inherits the curse of dimensionality inherent to tabular methods, and it is not intended to compete with deep reinforcement learning on high-dimensional benchmarks. Its purpose is to provide formal guarantees on specification satisfaction and on the value gap when policies learned on a discrete-space model are transferred to the continuous-space system. The case studies below are therefore chosen to be low-dimensional nonlinear systems in which these guarantees can be verified quantitatively.
\end{remark}}

\section{Case Studies}
To demonstrate the efficacy of the proposed framework, we present three case studies: (i) an omni-directional bot executing a temporal reach-avoid-stay task, (ii) a 2-DOF helicopter attitude stabilization task, and (iii) an inverted pendulum stabilization task. In all three case studies, we use uniform hyper-rectangular grids with the cell centers as representative states, as described in Remark~\ref{remark: grid}.

\subsection{Omni Bot}
\begin{figure}
    \centering
    \includegraphics[width=0.6\linewidth]{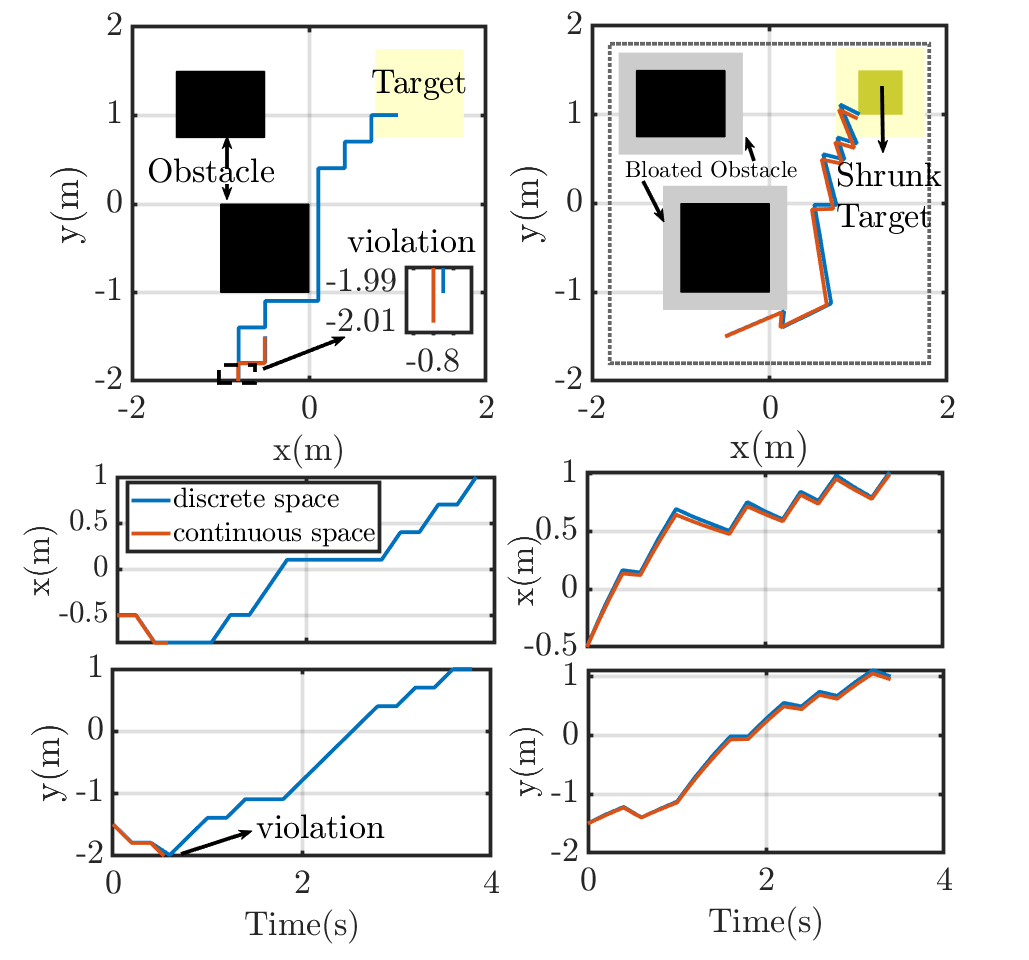}
    \caption{Omni bot responses: Standard discrete policy deployment (left) resulting in collision due to discretization error, versus the proposed $\delta$-ISS robust framework (right) ensuring strict $\epsilon$-bounded target acquisition.}
    \label{fig: mecanum plots}
\end{figure}

Consider an omnidirectional robot operating in a Gazebo simulator with a state space $X=[-2,2]\times[-2,2]$ and an action space $[-1,1]\times [-1,1]$. The mission objective is to satisfy the specification\footnote{While the formal definitions utilize discrete time steps $[a,b]_{\mathbb{N}}$, these specifications use actual time intervals $[a\tau,b\tau]$ (where $t = k\tau$ seconds) for intuitive interpretation.} $\phi:=\Diamond_{[0,4]}T \wedge \Box_{[0,4]} \neg O \wedge \Box_{[0,4]} X$ (Fig.~\ref{fig: mecanum plots}, left). The state space is discretized such that the maximum quantization error is $w_{max}=0.02$, and the input space is discretized into four directional primitives (up, down, left, right). We first synthesized a baseline controller on the standard discrete model using Algorithm~\ref{alg:q_learning} to satisfy the specification. A distance-based reward function was chosen for both obstacle avoidance and target reachability. 

When this standard discrete policy is deployed directly onto the continuous-space model in Gazebo \citep{1389727}, the mismatch between the discrete and continuous models causes the robot to collide with the obstacle (Fig.~\ref{fig: mecanum plots}, left - refer \href{https://youtu.be/hBAsAopkTe8}{video}). To resolve this, {a neural network based low-level controller $ u = g(x, \upsilon) $ was synthesized using the method \cite{basu2026neural}. The $ \delta $-ISS Lyapunov function is fixed as $ V(x,y) = \lVert x - y \rVert^2 $, which gives $ \underline{\alpha}(s) = \bar{\alpha}(s) = s^2 $, and we fix the functions $ \sigma(s) = c_0 s^2 $, $ \sigma_1(s) = c_1 s^2 $ and $ \sigma_2(s) = c_2 s^2 $ with hyperparameters $c_0, c_1, c_2 $. We see that the loss functions for the neural network converged with $c_0=0.095$, $c_1=0.72$ and $c_2=14.05$.} Evaluating the feasibility condition \eqref{eqn: epsilon theorem lyap condition} from Theorem~\ref{theorem: epsilon theorem 1} yields a required tracking bound of {$\epsilon=0.25$}. Finally, we synthesized a new robust mission controller on the closed-loop discrete abstraction using the modified specification \eqref{eqn: modified_specification}. As depicted in Fig.~\ref{fig: mecanum plots} (right), the continuous space trajectory maintains $\epsilon$-closeness to the discrete space model trajectory (validating Theorem~\ref{theorem: epsilon_closeness}). It successfully satisfies the original temporal reach-avoid-stay specification (as guaranteed by Theorem~\ref{theorem: ras_specification_transfer}).

\begin{figure}
    \centering
    \includegraphics[width=0.4\linewidth]{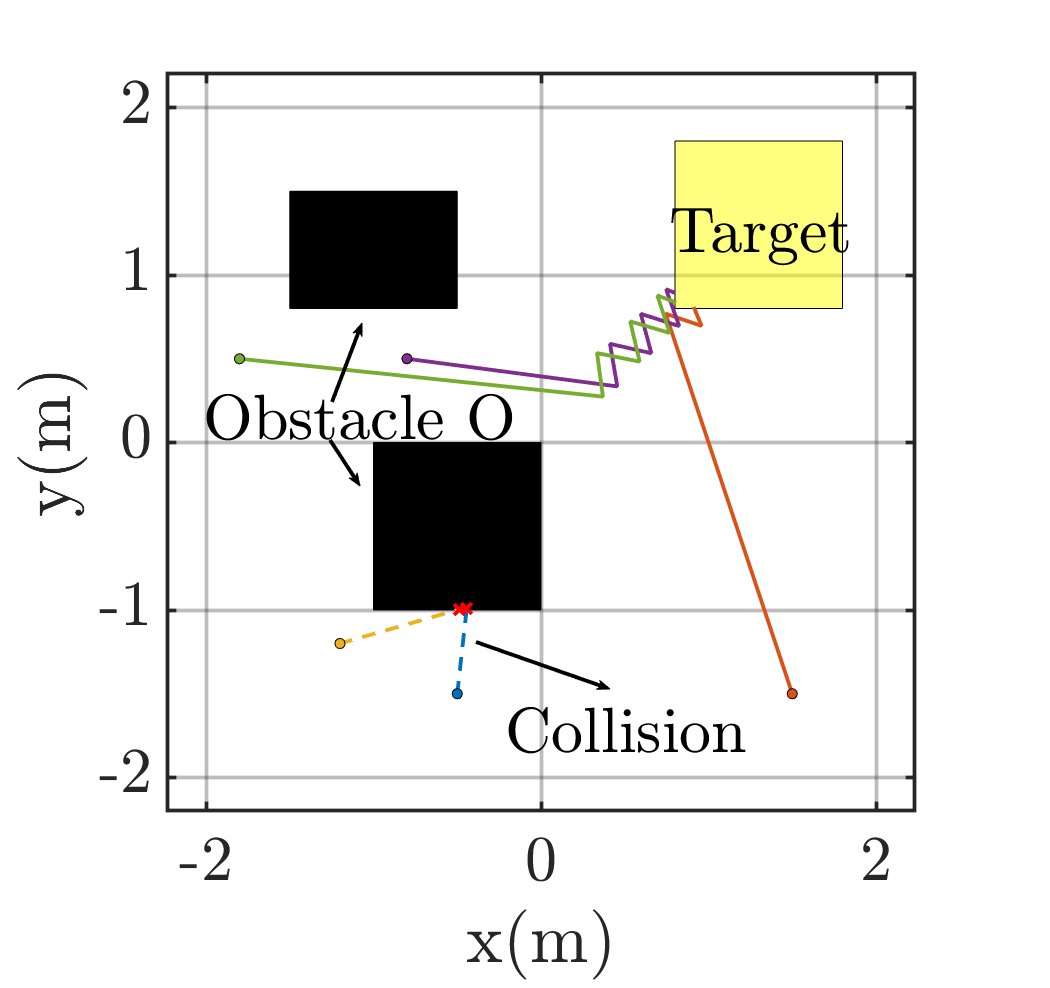}
    \caption{Continuous execution of a DQN policy from multiple initial conditions. The lack of formal safety guarantees leads to collisions with obstacles from varying valid starting states.}
    \label{fig: compare_multiple_init_cdtn}
\end{figure}

To benchmark the proposed $\delta$-ISS framework, we compare it against two baselines. First, we implemented an abstraction-based symbolic control approach \citep{alaoui2024discretize}. At the computationally tractable grid resolution of $w_{max}=0.02$, the non-deterministic over-approximation of the reachable set generated numerous spurious transitions into the obstacle regions. Consequently, the synthesis algorithm deemed the specification infeasible, failing to extract a valid controller without resorting to a computationally expensive grid size. Second, we evaluated a model-free Deep Q-Network (DQN) \citep{mnih2013playing} operating directly in the continuous state space. As visually demonstrated in Fig.~\ref{fig: compare_multiple_init_cdtn}, while the DQN empirically succeeds from certain initial conditions, its lack of formal convergence guarantees leads to collisions from alternative starting states. In contrast, our proposed $\delta$-ISS method synthesizes a formally guaranteed policy using a coarse grid, ensuring safe and deterministic continuous transfer. We compare our method against other methods in Table~\ref{tab: method_comparison}, evaluated on spatial \citep{donze2010robust} and temporal robustness \citep{9903850} metrics. For the proposed method, the spatial and temporal robustness values remain positive for both the discrete-space and continuous-space models (for brevity, Table~\ref{tab: method_comparison} reports only the continuous-space values; the corresponding discrete-space values are all positive). In contrast, for the other methods, the discrete-space model may have positive robustness, but the metrics become negative after the policy is transferred to the continuous-space model, as shown in Table~\ref{tab: method_comparison} and Fig.~\ref{fig: mecanum plots}.

\begin{table}[htbp]
\centering
\caption{Comparative Analysis with Existing Methodologies}
\label{tab: method_comparison}
\setlength{\tabcolsep}{3pt} 
\resizebox{\textwidth}{!}{
\begin{tabular}{l c c c c c}
\toprule
\textbf{Methodology} & 
\textbf{\begin{tabular}{@{}c@{}}Spatial \\ Rob. \citep{donze2010robust} \end{tabular}} & 
\textbf{\begin{tabular}{@{}c@{}}Temporal \\ Rob. \citep{9903850}\end{tabular}} & 
\textbf{\begin{tabular}{@{}c@{}}Comp. \\ Time\end{tabular}} & 
\textbf{\begin{tabular}{@{}c@{}}Conv. \\ Guar.\end{tabular}} & 
\textbf{\begin{tabular}{@{}c@{}}$\Delta Q$ \\ Loss\end{tabular}} \\
\midrule
Standard Tabular \citep{watkins1989learning} & $-0.05$ & Fails & 10 min & Yes & Unbounded \\
Abstraction-Based \citep{alaoui2024discretize} & NA & NA & 30 min & Yes & Sub-optimal \\
Deep Q-Network \citep{mnih2013playing} & $-0.02$ & Fails & 15 min & No & Unbounded \\
\textbf{Proposed $\delta$-ISS} & \textbf{0.5} & Guaranteed & \textbf{10 min} & \textbf{Yes} & $\boldsymbol{\mathcal{O}(\epsilon)}$ \\
\bottomrule
\end{tabular}%
}
\end{table}

\textbf{Empirical Parametric Analysis: }
To validate the theoretical bounds established in Section~\ref{section: two stage controller}, we conducted a sensitivity analysis evaluating the impact of the reward Lipschitz constant ($L_r$), the discount factor ($\gamma$), and the grid resolution ($w_{max}$) on policy optimality and feasibility. 

\begin{table}[htbp]
    \centering
    \caption{Empirical vs. Theoretical Q-value gap ($\Delta Q$)}
    \setlength{\tabcolsep}{6pt}
    \begin{tabular}{l c c c c}
        \toprule
        \textbf{Parameter} & \multicolumn{2}{c}{$\boldsymbol{\gamma = 0.5}$} & \multicolumn{2}{c}{$\boldsymbol{\gamma = 0.99}$} \\
        \cmidrule(lr){2-3} \cmidrule(lr){4-5}
        \textbf{Lipschitz constant ($L_r$)} & \textbf{10} & \textbf{100} & \textbf{10} & \textbf{100} \\
        \midrule
        Discrete Optimal $Q^{gd}_{{\pi}^*}$ & 2716.4 & 912.1  & 3167.9 & 632.3 \\
        Continuous True $Q^{gc}_{{\pi}^*}$  & 2712.5 & 869.1  & 3161.3  & 576.3 \\
        \midrule
        \textbf{Empirical Loss (Diff)} & \textbf{3.9} & \textbf{43.0} & \textbf{6.6} & \textbf{56.0} \\
        \textbf{Theoretical Bound} ($\frac{L_r \epsilon}{1 - \gamma}$) & 5.0 & 50.0 & 250.0 & 2500.0 \\
        \bottomrule
    \end{tabular}
    \label{tab: optimal_q_value}
\end{table}

\begin{figure*}[htbp]
    \centering
    \subfloat[Varying Lipschitz constant ($L_r$)]{
        \includegraphics[width=0.3\textwidth]{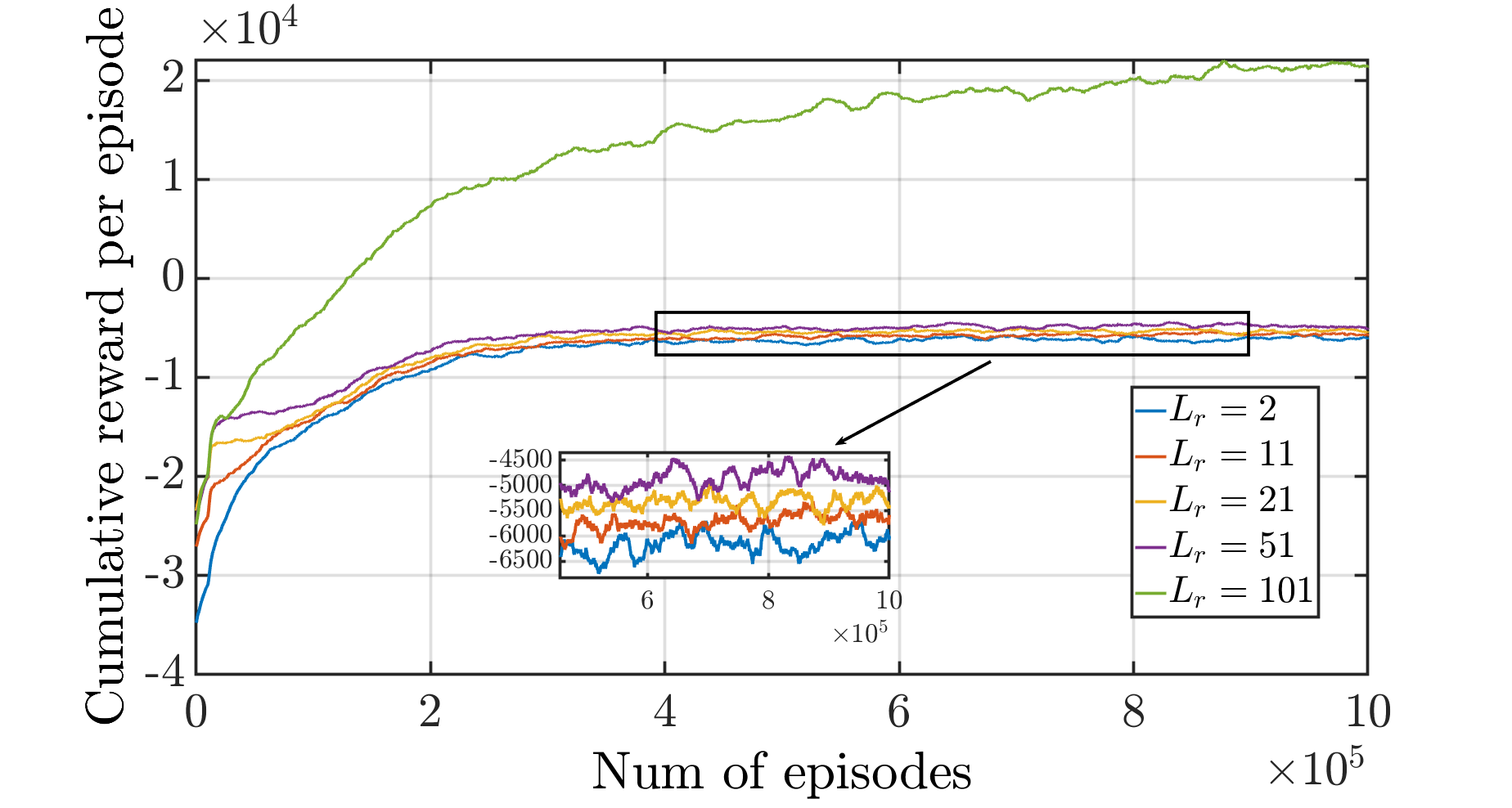}
        \label{fig: lipschitz_sweep}
    }
    \hfill
    \subfloat[Varying discount factor ($\gamma$)]{
        \includegraphics[width=0.3\textwidth]{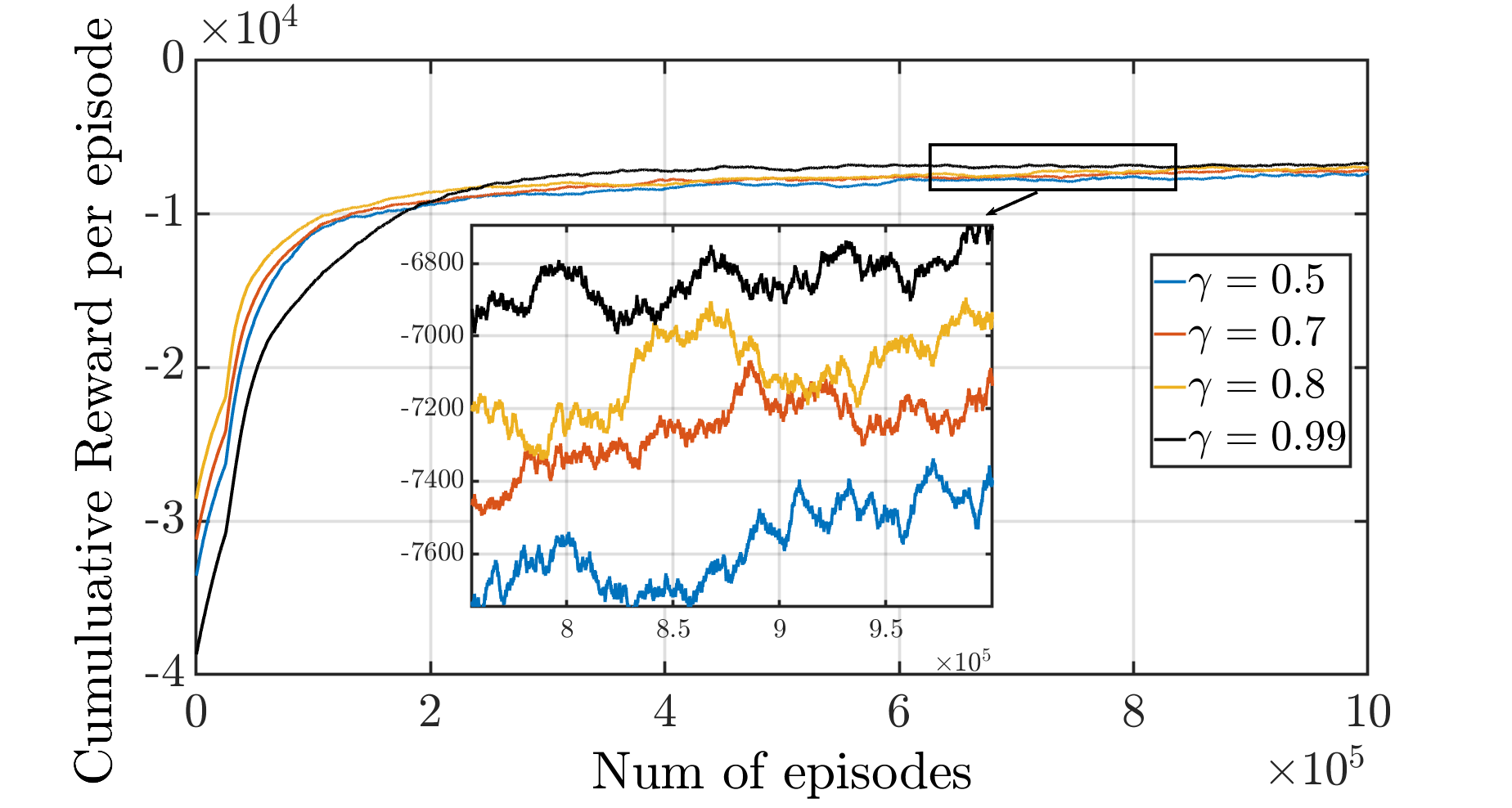}
        \label{fig: gamma_sweep}
    }
    \hfill
    \subfloat[Varying grid resolution ($w_{max}$)]{
        \includegraphics[width=0.3\textwidth]{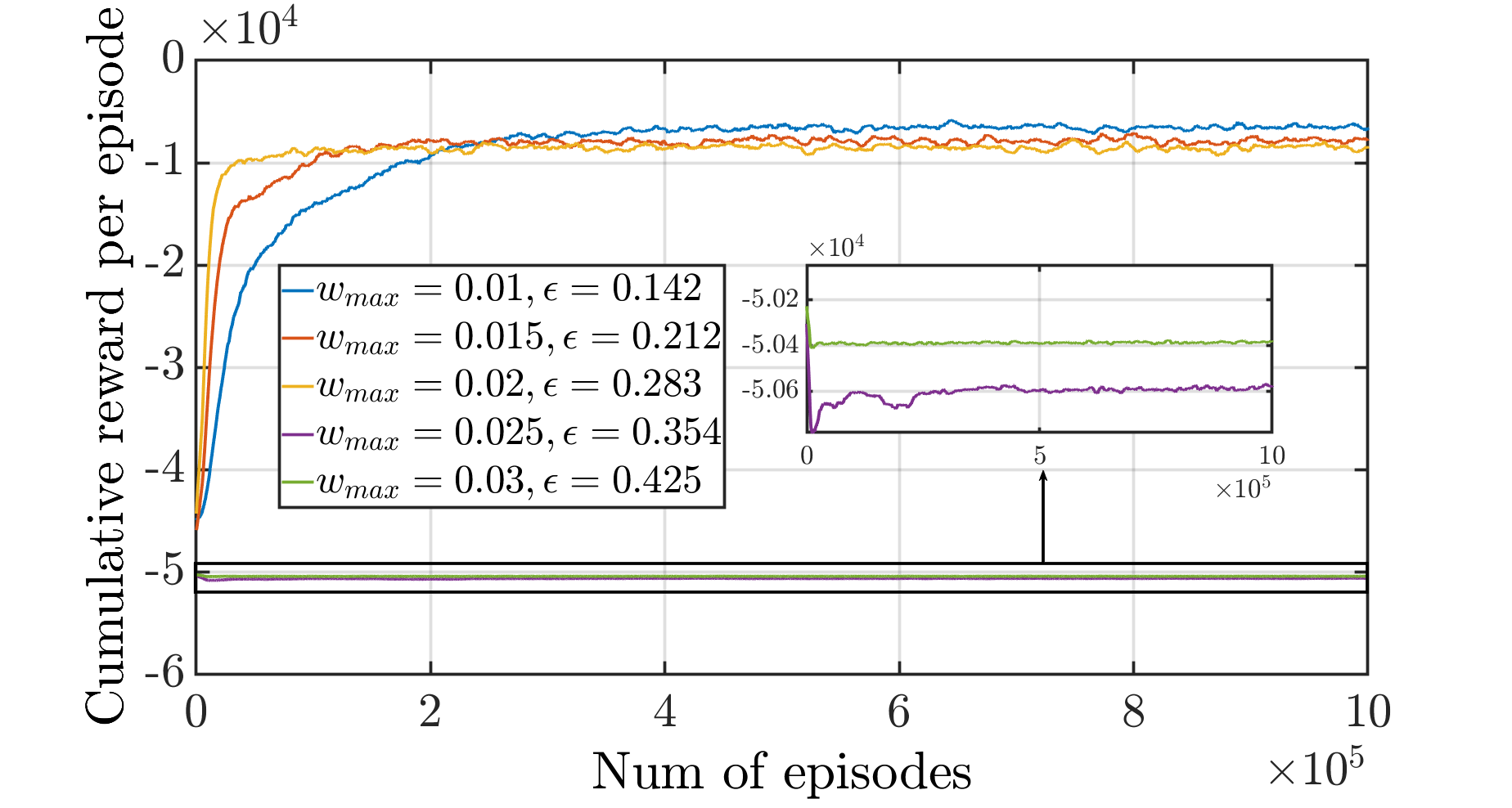}
        \label{fig: epsilon_sweep}
    }
    \caption{Empirical parametric analysis of the tabular Q-learning policy. \textbf{(a)} Lipschitz constant ($L_r$) sweep. \textbf{(b)} Discount factor ($\gamma$) sweep. \textbf{(c)} $w_{max}$ parameter sweep.}
    \label{fig: parametric_sweeps}
\end{figure*}

Table~\ref{tab: optimal_q_value} compares the empirical optimality loss against the theoretical maximum bound derived in Theorem~\ref{theorem: policy optimality transfer}. As the Lipschitz constant of the reward function increases, both the empirical loss and the theoretical bound increase. Crucially, the true empirical loss remains below the theoretical bound. The curves in Fig.~\ref{fig: lipschitz_sweep} reflect this sensitivity: a larger $L_r$ magnifies spatial reward sensitivity, causing higher variance in the Q-learning updates and noisier steady-state learning curves.

Regarding the discount factor, while $\gamma = 0.99$ yields a higher cumulative reward by prioritizing long-term returns (Fig.~\ref{fig: gamma_sweep}), Table~\ref{tab: optimal_q_value} shows that it significantly widens the theoretical optimality bound ($\frac{L_r \epsilon}{1-\gamma}$). This highlights a fundamental reinforcement learning trade-off: maximizing long-horizon returns inherently loosens the Q-value bounds \citep{kearns2002near}. Finally, Fig.~\ref{fig: epsilon_sweep} validates the geometric modification of the MITL specification \eqref{eqn: modified_specification}. While fine grids ($w_{max} \leq 0.02$) yield successful policies, excessively coarse grids ($w_{max} \geq 0.025$) force a large modifying margin ($\epsilon$). Consequently, the bloated obstacle set $O_\epsilon$ entirely engulfs the shrunk target $T_\epsilon$ or safe space $X_\epsilon$. This renders the abstraction infeasible, trapping the agent in a penalty loop (stabilizing near $-5 \times 10^4$). This confirms that while our $\delta$-ISS framework allows for tractable grid sizes, the resolution must remain sufficiently fine to preserve the mission's underlying specification.

\subsection{2-DOF Helicopter Model}
\begin{figure}
    \centering
    \includegraphics[width=0.6\linewidth]{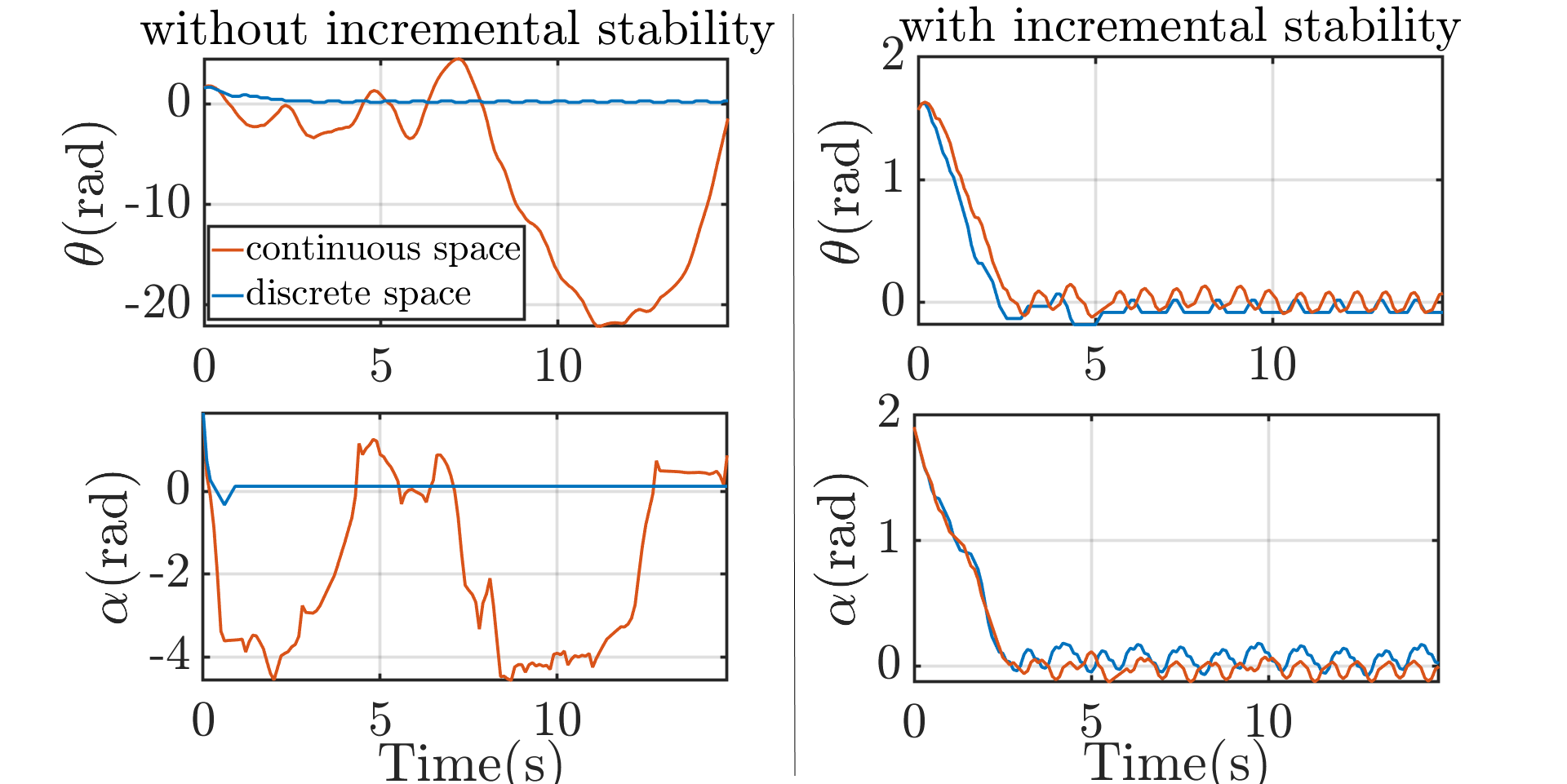}
    \caption{2-DOF Helicopter responses: Deployment of the standard discrete policy causing unstable oscillations (left), versus the $\delta$-ISS robust policy ensuring stable, bounded target acquisition (right).}
    \label{fig: helicopter plots}
\end{figure}

Consider the discrete-time 2-degree-of-freedom (2-DOF) helicopter dynamics \citep{8125901} for an attitude stabilization task. The state variables $\theta$ and $\alpha$ represent the pitch and the yaw angles, with the control input vector $\boldsymbol{u}(k)=[\tau_p,\tau_y]^T$ denoting their respective commanded torques. The mission objective is to stabilize the helicopter from an arbitrary initial orientation to a hover state at the origin. When a standard tabular Q-learning policy is synthesized on the discrete abstraction and deployed directly on the continuous plant, quantization errors, coupled with highly nonlinear dynamics, induce large deviations between the trajectories. As illustrated in Fig.~\ref{fig: helicopter plots} (left), while the idealized discrete model satisfies the stability specification, the true continuous trajectory becomes unstable and exhibits intense oscillations (refer \href{https://youtu.be/hBAsAopkTe8}{video}). To bridge this gap and guarantee robust trajectory transfer, we implement a low-level incrementally stabilizing controller \citep{sangeerth2025controller}. {This controller renders $\Sigma_g$ only incrementally input-to-state practically stable ($\delta$-ISpS), i.e., the right-hand side of \eqref{cdtn: second lyapunov cdtn} contains an additional constant $\tilde{c} > 0$. In this case, Lemma~\ref{lemma: real world delta iss} and Theorem~\ref{theorem: epsilon theorem 1} hold with the same proofs, with $\tilde{c}$ added to the right-hand side of \eqref{eqn: lyapunov_for_discrete_closed_loop}, and the feasibility condition \eqref{eqn: epsilon theorem lyap condition} becomes $\underline{\alpha}^{-1}\big((\bar{\alpha}-\sigma)(\epsilon) + \sigma_2(w_{max}) + \tilde{c}\big) \leq \epsilon$. Using the system parameters $\underline{\alpha}(s)=s^2$, $\bar{\alpha}(s)=1.1s^2$, $\sigma(s)=0.2s^2$, $\sigma_2(s)=15s^2$, $\tilde{c}=0.02$, and $w_{max}=0.05$, the condition requires $\epsilon \geq 0.742$, which is satisfied by selecting a guaranteed tracking bound of $\epsilon = 0.76$.} As shown in Fig.~\ref{fig: helicopter plots} (right), when the proposed $\delta$-ISS framework is active, the continuous space helicopter strictly maintains $\epsilon$-closeness to the idealized discrete trajectory (validating Theorem~\ref{theorem: epsilon_closeness}). Consequently, it achieves smooth practical stabilization to the target hover state, completely satisfying the practical stability specification as guaranteed by Theorem~\ref{theorem: stability_specification_transfer}. Velocity trajectories ($\dot{\theta}, \dot{\alpha}$) exhibit similar bounded behavior, and their plots are omitted for brevity.

\subsection{Inverted Pendulum}
\begin{figure}
    \centering
    \includegraphics[width=0.6\linewidth]{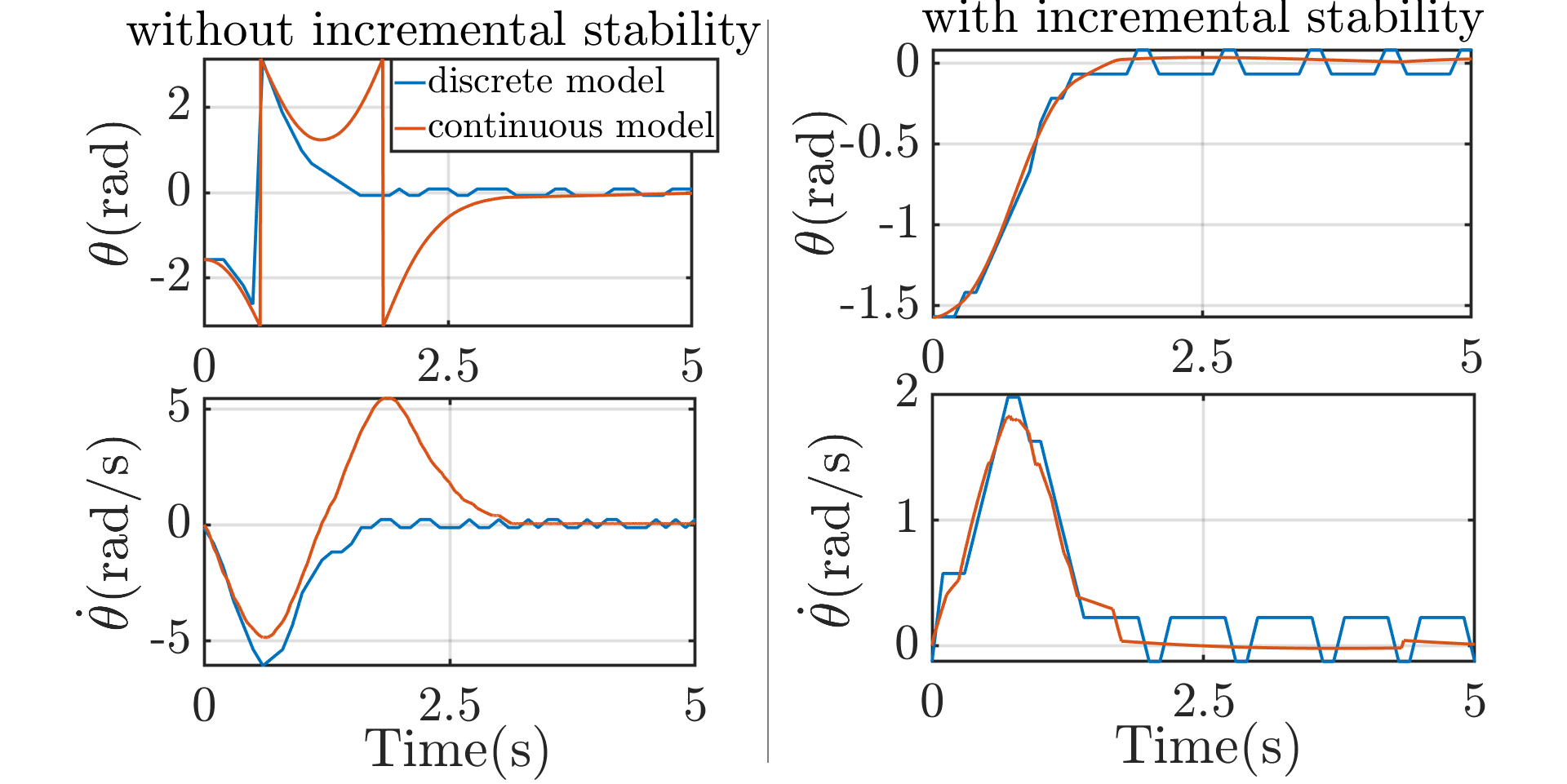}
    \caption{Inverted pendulum responses: Standard discrete policy deployment causing a severe temporal delay and downward swing (left), versus the proposed $\delta$-ISS robust policy ensuring direct upright stabilization (right).}
    \label{fig: inverted pendulum plots}
\end{figure}

Consider the discrete-time inverted pendulum dynamics, in which the state variables are the angular position and angular velocity, and the control input is the applied torque. The mission objective is to synthesize a discrete tabular Q-learning policy to stabilize the system at the inherently unstable upright equilibrium point ($x_1=0, x_2=0$). As shown in Fig.~\ref{fig: inverted pendulum plots} (left), deploying the standard discrete policy directly onto the continuous plant results in a significant behavioral mismatch. While the initial trajectories appear close, the accumulated quantization error eventually forces the continuous space pendulum to fall toward the stable downward equilibrium, then swing back up to the inverted position. This detour severely violates the temporal efficiency (in terms of time to reach the target) which is better in the discrete space model. For time-critical missions, this unmodeled delay constitutes a critical specification failure. To resolve this, we employ a $\delta$-ISS feedback controller. Evaluating the feasibility criterion \eqref{eqn: epsilon theorem lyap condition} from Theorem~\ref{theorem: epsilon theorem 1} yields a tight guaranteed tracking bound of $\epsilon=0.5$. As depicted in Fig.~\ref{fig: inverted pendulum plots} (right), the proposed framework ensures the continuous space trajectory remains strictly $\epsilon$-close to the nominal discrete path (Theorem~\ref{theorem: epsilon_closeness}). Consequently, the continuous system achieves direct stabilization at the upright equilibrium (Theorem~\ref{theorem: stability_specification_transfer}) while achieving a Q-value close to that predicted on the discrete-space model (Theorem~\ref{theorem: policy optimality transfer}).

\section{Conclusion}
This paper presented a hierarchical framework that bridges discrete tabular Q-learning and continuous-space systems. By employing a continuous $\delta$-ISS tracking controller to actively bound the drift, we systematically modify the specification rather than relying on conservative state-space abstractions. This guarantees safe policy transfer with a strictly bounded value gap of $\mathcal{O}(\epsilon)$ between the discrete-space and continuous-space models. In this work, the guarantees apply to the input sequence generated by $\pi^*$ on the discrete-space model and applied open-loop to the continuous-space system. Future work will extend them to state-feedback execution of $\pi^*$ on the continuous-space system, and will scale this architecture beyond tabular methods by combining the $\delta$-ISS tracking guarantees with deep reinforcement learning algorithms for higher-dimensional systems.

\section{Appendix}
\subsection{Proof of Theorem~\ref{theorem: stability_specification_transfer}}
\label{proof: stability_specification_theorem_proof}
\begin{proof}
The proof follows directly from Theorem~\ref{theorem: epsilon_closeness}. By the definition of stability, there exists some $K>0$ such that for all $k \geq K$, the discrete state satisfies $\boldsymbol{x}_{\hat{x}_0\boldsymbol{\hat{\upsilon}}_{\hat{x}_0}}^{gd}(k) \in \hat{X}_{eq}$. Let $\text{dist}(x, \hat{X}_{eq}) := \inf_{\hat{z} \in \hat{X}_{eq}} \lVert x - \hat{z} \rVert$ denote the minimum distance from a point $x$ to the equilibrium set. Because Theorem~\ref{theorem: epsilon_closeness} guarantees the trajectory divergence is uniformly bounded by $\epsilon$, it trivially follows for all $k \geq K$ that: 
$\text{dist}(\boldsymbol{x}^{gc}_{x_0\boldsymbol{\hat{\upsilon}}_{\hat{x}_0}}(k), \hat{X}_{eq}) \leq \lVert \boldsymbol{x}^{gc}_{x_0\boldsymbol{\hat{\upsilon}}_{\hat{x}_0}}(k) - \boldsymbol{x}^{gd}_{\hat{x}_0\boldsymbol{\hat{\upsilon}}_{\hat{x}_0}}(k) \rVert \leq \epsilon.$
Thus, as $k \to \infty$, the continuous system achieves practical stability with an ultimate bound of $\epsilon$ relative to the discrete equilibrium set $\hat{X}_{eq}$. This completes the proof. 
\end{proof}

\subsection{Proof of Theorem~\ref{theorem: ras_specification_transfer}}
\label{proof: ras_specification_theorem_proof}
\begin{proof}
Let the discrete policy ${\pi}^*$ generate an input sequence $\boldsymbol{\hat{\upsilon}}_{\hat{x}_0}$ such that the nominal trajectory $\boldsymbol{x}^{gd}_{\hat{x}_0\boldsymbol{\hat{\upsilon}}_{\hat{x}_0}}$ successfully satisfies the modified specification (reaching $T_\epsilon$, avoiding $O_\epsilon$, and staying within $X_\epsilon$). Given the initial condition $\lVert x_0-\hat{x}_0 \rVert \leq \epsilon$, Theorem~\ref{theorem: epsilon_closeness} guarantees that the continuous state $\boldsymbol{x}^{gc}_{{x}_0\boldsymbol{\hat{\upsilon}}_{\hat{x}_0}}(k)$ remains strictly confined within the closed safety ball $\mathcal{B}(\boldsymbol{x}^{gd}_{\hat{x}_0\boldsymbol{\hat{\upsilon}}_{\hat{x}_0}}(k),\epsilon)$ for all $k \in \mathbb{N}$. We now verify the original constraints:

\textbf{Avoid ($O$):} For all $k \in [c,d]_\mathbb{N}$, $\boldsymbol{x}^{gd}_{\hat{x}_0\boldsymbol{\hat{\upsilon}}_{\hat{x}_0}}(k)\notin O_\epsilon$. By the geometric definition of $O_\epsilon$, every physical point in the obstacle set $O$ is strictly farther than $\epsilon$ from the discrete trajectory: $\lVert \boldsymbol{x}^{gd}_{\hat{x}_0\boldsymbol{\hat{\upsilon}}_{\hat{x}_0}}(k) - \bar{x} \rVert > \epsilon$ for all $\bar{x} \in O$. Applying the reverse triangle inequality and our $\epsilon$-tracking bound yields:
$\lVert \boldsymbol{x}^{gc}_{{x}_0\boldsymbol{\hat{\upsilon}}_{\hat{x}_0}}(k)-\bar{x} \rVert \geq \lVert \boldsymbol{x}^{gd}_{\hat{x}_0\boldsymbol{\hat{\upsilon}}_{\hat{x}_0}}(k)-\bar{x} \rVert -\lVert \boldsymbol{x}^{gd}_{\hat{x}_0\boldsymbol{\hat{\upsilon}}_{\hat{x}_0}}(k)-\boldsymbol{x}^{gc}_{{x}_0\boldsymbol{\hat{\upsilon}}_{\hat{x}_0}}(k) \rVert > \epsilon-\epsilon=0$.
Consequently, $\boldsymbol{x}^{gc}_{{x}_0\boldsymbol{\hat{\upsilon}}_{\hat{x}_0}}(k)\notin O$ for all $k \in [c,d]_\mathbb{N}$, strictly satisfying the avoidance constraint.

\textbf{Stay ($X$):} For all $k \in [0,t_c]_\mathbb{N}$, $\boldsymbol{x}^{gd}_{\hat{x}_0\boldsymbol{\hat{\upsilon}}_{\hat{x}_0}}(k)\in X_\epsilon$. By the definition of $X_\epsilon$, the entire safety ball $\mathcal{B}(\boldsymbol{x}^{gd}_{\hat{x}_0\boldsymbol{\hat{\upsilon}}_{\hat{x}_0}}(k),\epsilon)$ is contained within $X$. Since the continuous state always resides inside this ball, $\boldsymbol{x}^{gc}_{{x}_0\boldsymbol{\hat{\upsilon}}_{\hat{x}_0}}(k)\in X$ for all $k \in [0,t_c]_\mathbb{N}$.

\textbf{Reach ($T$):} Because the discrete model fulfills the tightened target condition, there exists a finite time index $k_i \in [a,b]_\mathbb{N}$ where $\boldsymbol{x}^{gd}_{\hat{x}_0\boldsymbol{\hat{\upsilon}}_{\hat{x}_0}}(k_i)\in T_\epsilon$. By the definition of $T_\epsilon$, $\mathcal{B}(\boldsymbol{x}^{gd}_{\hat{x}_0\boldsymbol{\hat{\upsilon}}_{\hat{x}_0}}(k_i),\epsilon)\subseteq T$. The continuous plant's state at $k_i$ lies within this ball, ensuring it reaches the original target set $T$.

This confirms that the continuous trajectory $\boldsymbol{x}^{gc}_{{x}_0\boldsymbol{\hat{\upsilon}}_{\hat{x}_0}}$ satisfies the original mission specification.
\end{proof}

\end{document}